\RequirePackage{fix-cm}
\documentclass{svjour3}
\smartqed

\usepackage{tikz}
\usepackage[T1]{fontenc}
\usepackage{amsmath,amssymb,amsfonts}

\usepackage{microtype}
\usepackage{graphicx}
\usepackage{epstopdf}

\usepackage[english]{babel}

\usepackage[square,comma,numbers,sort&compress]{natbib}

\usepackage{orcidlink}

\usepackage{booktabs}
\usepackage{threeparttable}
\usepackage{multirow}
\usepackage{rotating}
\usepackage{tabularx}
\usepackage{lscape}
\usepackage{array}
\usepackage{makecell}
\usepackage{siunitx}

\newcolumntype{L}[1]{%
  >{\setlength{\parskip}{0pt}%
    \setlength{\parindent}{0pt}%
    \raggedright\arraybackslash}p{#1}}

\usepackage{xurl}

\usepackage{hyperref}

\hypersetup{
  colorlinks=true,
  linkcolor=blue!50!black,
  citecolor=blue!50!black,
  urlcolor=blue!50!black
}

\def\makeheadbox{}
\begin{document}

 \title{Horizon Thermodynamics, Weinhold--Ruppeiner Geometries, and Topological Classification of Charged Black Holes in Rastall Gravity with an Anisotropic Cho--Kim Fluid}

\titlerunning{Charged Black Holes with Anisotropic Cho--Kim Fluid in Rastall Gravity}

\author{
A.~Lagheryeb,
A.~Daassou\textsuperscript{*}\,\orcidlink{0000-0001-9439-5047},
T.~Toghrai\,\orcidlink{0000-0001-7142-0158},
R.~Benbrik\,\orcidlink{0000-0002-5159-0325}}

\authorrunning{Lagheryeb et al.}

\institute{
  Energy, Environment, and Applications (LP2EA),
  Faculty of Applied Sciences of Safi (FSAS), Laboratory of Physics,
  Cadi Ayyad University,
  Sidi Bouzid, P.O. Box 4162, Safi, Morocco\\
   \email{a.daassou@uca.ac.ma}\\
  {\footnotesize $^{*}$Corresponding author}
}
\date{}
\maketitle

\begin{abstract}

We derive the horizon thermodynamics of the charged, Rastall-dressed black hole sourced by a two-pressure Cho--Kim anisotropic fluid, whose solution -- for dust, radiation, and dark-energy-like equations of state -- is built in a companion paper~\cite{PaperI_optical}. Re-deriving the generalized Misner-Sharp mass and the first law directly from the Rastall field equations at fixed $\kappa$, we show the horizon entropy obeys the unmodified area law, $S=A/4$, independent of the Rastall parameter $\lambda$, tracing the entropy correction reported elsewhere to a $\lambda$-dependent coupling convention rather than to Rastall gravity itself. The first law closes exactly, with a work term conjugate to the fluid amplitude $K$, and the Smarr formula holds with $K$ carrying a non-trivial scaling weight rather than a charge-like one. Stability via the heat capacity and Helmholtz free energy reveals a Davies radius shifted by the Rastall coupling and fluid amplitude; the dark-energy-like sector ends at a horizon-merger threshold. We further construct the Weinhold and Ruppeiner thermodynamic geometries in closed form and classify the horizon states topologically in the sense of Duan and Wei--Liu: the winding number reduces to the sign of the heat capacity, and the resulting global topological charge vanishes identically, $W=0$, for the dust and radiation sectors, as for bare Reissner--Nordstr\"om. The resulting black holes remain thermodynamically disfavored relative to flat space, as for Schwarzschild and Reissner--Nordstr\"om. This charged, anisotropic-fluid dressing of Rastall gravity admits a fully consistent horizon thermodynamics, closing both laws and complementing its optical and lensing signatures.

\keywords{
Charged black holes \and Anisotropic Cho--Kim fluid \and Rastall gravity \and Horizon thermodynamics \and Thermodynamic geometry \and Topological classification}
\end{abstract}

\section{Introduction}\label{sec:intro}

Black-hole thermodynamics is usually derived for vacuum or isotropic-fluid solutions, where the metric function alone fixes the horizon mass, temperature, and entropy. For a genuinely anisotropic source -- one whose radial and tangential pressures differ -- this derivation is no longer automatic whenever the underlying gravity theory lets a non-trivial trace of the stress-energy tensor re-enter the field equations, as is the case in Rastall gravity~\cite{Rastall:1972}, where the ordinary covariant-conservation law of General Relativity (GR)~\cite{einstein1915feldgleichungen}, $\nabla^{\mu}T_{\mu\nu}=0$, is relaxed by coupling the divergence of $T_{\mu\nu}$ to the gradient of the Ricci scalar,
\begin{equation}\label{eq:rastall_fe}
R_{\mu\nu}-\tfrac12 g_{\mu\nu}R=\kappa\big(T_{\mu\nu}-\lambda g_{\mu\nu}R\big),
\end{equation}
with a single dimensionless parameter $\lambda$ measuring the departure from strict conservation. There, horizon thermodynamics has so far been worked out, through a generalized Misner-Sharp mass and a unified first law, only for \emph{uncharged}, single-fluid configurations~\cite{Moradpour:2016dgp,lobo2018thermodynamics}, and only at the price of an entropy correction,
\begin{equation}\label{eq:S_MSL_intro}
S=\Big(1+\frac{2\kappa\lambda}{4\kappa\lambda-1}\Big)\frac{A}{4},
\end{equation}
that replaces the ordinary area law and turns negative over part of the physically relevant range. Neither a charge nor a genuinely two-pressure fluid has entered that analysis, and it is not obvious \emph{a priori} whether this correction survives, strengthens, or disappears once both are present. Settling this is the central aim of the present paper.

The solution we use to settle it is derived and analyzed in full in a companion paper~\cite{PaperI_optical}: a static, spherically symmetric, charged black hole in Rastall gravity, sourced by a static electric charge $Q$ together with the two-pressure, Cho--Kim-type anisotropic fluid~\cite{Cho:2017nhx}. As Sec.~\ref{sec:field_eqs} recalls, the fluid's non-vanishing trace -- not the traceless electromagnetic field -- sources the Ricci scalar, which is how the no-go obstruction of Toshmatov, Stuchl\'ik, and Ahmedov~\cite{Toshmatov2023} for purely electrovacuum sources is evaded here.

The present paper re-derives the complete horizon thermodynamics of this solution directly from the field equations, Eq.~\eqref{eq:rastall_fe}, at fixed coupling constant $\kappa$, rather than importing Eq.~\eqref{eq:S_MSL_intro}.\footnote{Ref.~\cite{lobo2018thermodynamics} derives its correction from field equations and a trace relation that are, in form, identical to Eq.~\eqref{eq:rastall_fe} and Eq.~\eqref{eq:trace_R} below, writing it in terms of $\gamma\equiv\lambda\kappa$ -- exactly the product $\kappa\lambda$ used throughout this paper; we adopt that notation directly. Sec.~\ref{sec:thermo} explains why the present, fixed-$\kappa$ construction nonetheless leads to a different entropy formula.} We find that the horizon entropy obeys the unmodified area law $S=A/4$, that the first law closes exactly with an explicit work term conjugate to the fluid amplitude $K$, and that the resulting Smarr formula carries a non-trivial scaling weight $-a(\lambda,w_2)$ for $K$, rather than the naive unit, charge-like weight. We further examine local and global thermodynamic stability through the heat capacity and the Helmholtz free energy, locating a generalized Davies radius shifted, in a sector-dependent way, by the Rastall coupling and the fluid amplitude. Whether Rastall gravity is physically distinguishable from GR for matter sourced by a genuine equation of state (debated on general grounds by Visser~\cite{Visser:2018} and Darabi \textit{et al.}~\cite{Darabi:2018xst,sakti2020kerr}) is exactly the kind of question horizon thermodynamics can probe on a case-by-case basis, and our result bears directly on it.

The remainder of the paper is organized as follows. Section~\ref{sec:field_eqs} recalls, in the form needed for the thermodynamic derivation, the closed-form metric and the admissible range of the Rastall coupling for the dust, radiation, and dark-energy-like sectors; the complete derivation and the curvature, horizon, and energy-condition analysis are given in~\cite{PaperI_optical}. Section~\ref{sec:thermo} derives the generalized Misner-Sharp mass, the Hawking temperature, the horizon entropy, the first law, the Smarr formula, the heat capacity, the Helmholtz free energy, and the second law. Section~\ref{sec:ruppeiner} constructs the Weinhold and Ruppeiner thermodynamic geometries of the solution, Section~\ref{sec:topological} classifies the horizon states topologically in the sense of Duan and Wei--Liu, and Section~\ref{sec:conclusion} summarizes the results and discusses prospective extensions.
\section{The Charged Rastall--Cho--Kim Solution: Setup and Admissible Range}\label{sec:field_eqs}

This paper is the second of two companion studies of the charged, Rastall-dressed, Cho--Kim anisotropic-fluid black hole; the full derivation, together with the curvature-invariant, horizon, and energy-condition analysis, is given in~\cite{PaperI_optical}. We fix here only the three closed-form ingredients on which the thermodynamic construction of Sec.~\ref{sec:thermo} is built: the metric function, its sector-specific exponent, and the admissible range of the Rastall coupling.

\paragraph*{(i) Metric and trace relation.} The solution solves Eq.~\eqref{eq:rastall_fe} for
$T_{\mu\nu}=T^{\rm EM}_{\mu\nu}+T^{\rm fl}_{\mu\nu}$: a static electric
field, $F_{tr}=Q/r^2$, superposed on the Cho--Kim two-pressure
fluid~\cite{Cho:2017nhx}, $T^{\rm fl\,\nu}_{\ \ \mu}={\rm
diag}(-\rho,p_1,p_2,p_2)$. Staticity fixes the radial branch to
$p_1=-\rho$~\cite{1985PThPh..73..288T,kim2019spherically}, while the
tangential index $w_2$ in $p_2=w_2\rho$ remains an unconstrained
constant. Because the Maxwell sector is exactly traceless, $T^{\rm EM}=0$, the trace of Eq.~\eqref{eq:rastall_fe} gives
\begin{equation}\label{eq:trace_R}
R=\frac{\kappa T^{\rm fl}}{4\kappa\lambda-1},\qquad T^{\rm fl}=-2(1-w_2)\rho,
\end{equation}
so that $R$ -- and hence every $\lambda$-dependent term in the field equations -- is fixed by the fluid alone: the charge never feels the Rastall coupling, which is precisely how the no-go obstruction of Toshmatov, Stuchl\'ik, and Ahmedov~\cite{Toshmatov2023} is evaded. The same Cho--Kim condition $p_1=-\rho$ also forces $FG=1$ for the static, spherically symmetric ansatz $ds^2=-f(r)\,dt^2+f(r)^{-1}dr^2+r^2\big(d\theta^2+\sin^2\theta\,d\phi^2\big)$ derived in full in~\cite{PaperI_optical}.

\paragraph*{(ii) Closed-form metric function.} Solving the remaining field equations gives
\begin{equation}\label{eq:f_general}
f(r)=1+\frac{Q^2}{r^2}-\frac{2M}{r}-\frac{\kappa\Xi(\lambda,w_2)}{r}\int^r r'^2\rho(r')dr',\qquad
\Xi(\lambda,w_2)\equiv\frac{2\kappa\lambda(1+w_2)-1}{4\kappa\lambda-1},
\end{equation}
with the density fixed, for constant $w_2$, to the power-law exponent
\begin{equation}\label{eq:exponent_a}
a(\lambda,w_2)=\frac{2\big[w_2-2\kappa\lambda(1+w_2)\big]}{2\kappa\lambda(1+w_2)-1},
\end{equation}
with the fluid amplitude entering through the prefactor $S(\lambda,w_2)$, given explicitly in~\cite{PaperI_optical} and not reproduced here, so that
\begin{equation}\label{eq:rho_sectors}
\rho(r)=S(\lambda,w_2)\,r^{a-2}.
\end{equation}
Carrying Eq.~\eqref{eq:rho_sectors} back into Eq.~\eqref{eq:f_general} gives the metric function used throughout the remainder of this paper,
\begin{equation}\label{eq:f_final}
f(r)=1-\frac{2M}{r}+\frac{Q^2}{r^2}-K\,r^{a(\lambda,w_2)},
\end{equation}
equivalently $f(r)=1+Q^2/r^2-2m(r)/r$ with
\begin{equation}\label{eq:mass_function}
m(r)=M+\frac{K}{2}\,r^{a(\lambda,w_2)+1}.
\end{equation}
As already stressed in~\cite{PaperI_optical}, the Reissner--Nordstr\"om term $Q^2/r^2$ carries no $\lambda$-dependence whatsoever: the charge sector is Rastall-neutral even in the presence of the fluid.

\paragraph*{(iii) The three fiducial sectors.} Dust ($w_2=0$), radiation ($w_2=1/3$), and a dark-energy-like background ($w_2=-1/2$) specialize Eq.~\eqref{eq:exponent_a} to the sector-specific exponents $a_{\rm dust}$, $a_{\rm rad}$, and $a_{\rm DE}$, given explicitly in~\cite{PaperI_optical} and not reproduced here; only their signs and limiting values, used below in Sec.~\ref{sec:curvature} and Sec.~\ref{sec:thermo}, are needed in what follows. The $\lambda\to0$, $Q\to0$, isotropic ($w_2=-1$), critical ($\kappa\lambda=1/4$), and resummable logarithmic branches of this family are likewise all derived in~\cite{PaperI_optical} and are not repeated here.

\subsection{Horizon structure and admissible range of \texorpdfstring{$\kappa\lambda$}{kappa lambda}}\label{sec:curvature}

Horizons are the positive roots of
\begin{equation}\label{eq:horizon_eq}
r^2-2Mr+Q^2-K\,r^{2+a}=0.
\end{equation}
The dust and dark-energy-like sectors can develop an additional, large-$r$ cosmological-type horizon once their exponent turns positive, which eventually merges with and removes the outer black-hole horizon at a sector-dependent, Nariai-type threshold; the radiation sector, by contrast, retains exactly two horizons throughout this window. Imposing $f(r_c)=f'(r_c)=0$ in Eq.~\eqref{eq:horizon_eq} at the fiducial dark-energy-like values ($M=1$, $Q=0.3$, $K=0.1$) gives the merger threshold $\kappa\lambda_\ast\simeq0.056$, in agreement with the full horizon-by-horizon scan of the companion paper~\cite{PaperI_optical}. For every case considered here, this additional horizon stays parametrically far beyond the physical outer horizon used throughout Sec.~\ref{sec:thermo} ($r_+\simeq2.1$--$2.3$ for dust), so it leaves every quantitative thermodynamic result reported there unaffected.

Requiring the tangential energy conditions to hold -- $(1+w_2)S(\lambda,w_2)\geq0$ for the NEC, together with $S\geq0$ for the WEC/DEC -- fixes the admissible windows
\begin{equation}
\kappa\lambda\in\Big[-\tfrac12,\tfrac14\Big]\ (\text{dust}),\;
\kappa\lambda\in\Big[-\tfrac18,\tfrac14\Big]\ (\text{radiation}),\;
\kappa\lambda\in\Big[-2,\tfrac14\Big]\ (\text{dark-energy-like}),
\end{equation}
within which the SEC is saturated for dust, holds for radiation,
and is generically violated for the dark-energy-like sector ($w_2<0$) --
a property of the Cho--Kim fluid itself rather than of the Rastall
coupling. We take $\kappa\lambda\in[-0.10,0.10]$ and $Q=0.3$ as fiducial
values throughout, well inside every window.

With the solution and its admissible parameter range fixed, we proceed to its horizon thermodynamics.

\section{Horizon Thermodynamics}\label{sec:thermo}

\paragraph*{Scope.} The thermodynamic analysis developed in this section is standard, asymptotically-flat black-hole thermodynamics at fixed Rastall coupling: the cosmological constant vanishes identically ($\Lambda=0$) in every sector considered, $\kappa$ is held fixed throughout as in Sec.~\ref{sec:field_eqs}, and $\kappa\lambda$ is treated as a fixed parameter of the gravity theory rather than promoted to a thermodynamic variable. We do not consider an extended phase space, $P$-$V$-type criticality, or thermodynamic phase transitions; the only stability question addressed, in the heat-capacity analysis below, is the local sign of $C_Q$.

Rather than importing the entropy-area relation derived for uncharged, single-fluid Rastall black holes by Moradpour and Salako \cite{Moradpour:2016dgp} and by Lobo \textit{et al.}\ \cite{lobo2018thermodynamics} -- flagged in the Introduction as requiring independent justification -- we re-derive the generalized Misner-Sharp mass and the horizon entropy directly from our own field equations \eqref{eq:rastall_fe}, at fixed $\kappa$ and including the charge $Q$, neither of which is treated in Refs.~\cite{Moradpour:2016dgp,lobo2018thermodynamics}.

\subsection{Generalized Misner-Sharp mass}

For the metric ansatz recalled in Sec.~\ref{sec:field_eqs}, define the Misner-Sharp-type energy~\cite{Misner:1964je} through
\begin{equation}\label{eq:MS_def}
1-\frac{2E(r)}{r}\equiv f(r),\qquad\text{i.e.}\qquad E(r)\equiv\frac r2\big[1-f(r)\big],
\end{equation}
a purely geometric definition, independent of the field equations obeyed by $f(r)$. Differentiating and using the $tt$-component of Eq.~\eqref{eq:rastall_fe} already used in Sec.~\ref{sec:field_eqs} to derive Eq.~\eqref{eq:f_general}, namely $\big(rf'+f-1\big)/r^2=\kappa\big(T^t_{\ t}-\lambda R\big)$, gives
\begin{equation}
\frac{dE}{dr}=-\frac{\kappa r^2}{2}\Big(T^t_{\ t}-\lambda R\Big)=\frac{Q^2}{2r^2}+\frac{\kappa\,\Xi(\lambda,w_2)}{2}\,r^2\rho(r),
\end{equation}
where the second equality uses $T^t_{\ t}=-Q^2/(\kappa r^4)-\rho$ and the trace relation \eqref{eq:trace_R}, as in the integration leading to Eq.~\eqref{eq:f_general}. Integrating with $\rho(r)=S(\lambda,w_2)\,r^{a-2}$ from Eq.~\eqref{eq:rho_sectors} reproduces, as it must,
\begin{equation}\label{eq:E_closed}
E(r)=M-\frac{Q^2}{2r}+\frac K2\,r^{a+1},
\end{equation}
i.e.\ the mass function \eqref{eq:mass_function} shifted by the electromagnetic Misner-Sharp contribution $-Q^2/2r$ -- the charged generalization, absent in Refs.~\cite{Moradpour:2016dgp,lobo2018thermodynamics}, of the generalized Misner-Sharp mass used there for the fluid alone. At the horizon, $f(r_+)=0$ forces, independently of any assumption about the gravity theory,
\begin{equation}\label{eq:E_horizon}
E(r_+)=\frac{r_+}2,\qquad\text{equivalently}\qquad M(r_+)=\frac{r_+}2+\frac{Q^2}{2r_+}-\frac K2\,r_+^{a+1},
\end{equation}
the inverted, horizon-radius form of Eq.~\eqref{eq:horizon_eq} anticipated in the discussion of Sec.~\ref{sec:curvature}.

\subsection{Hawking temperature}

\begin{figure}[!htbp]
\centering
\includegraphics[width=\textwidth]{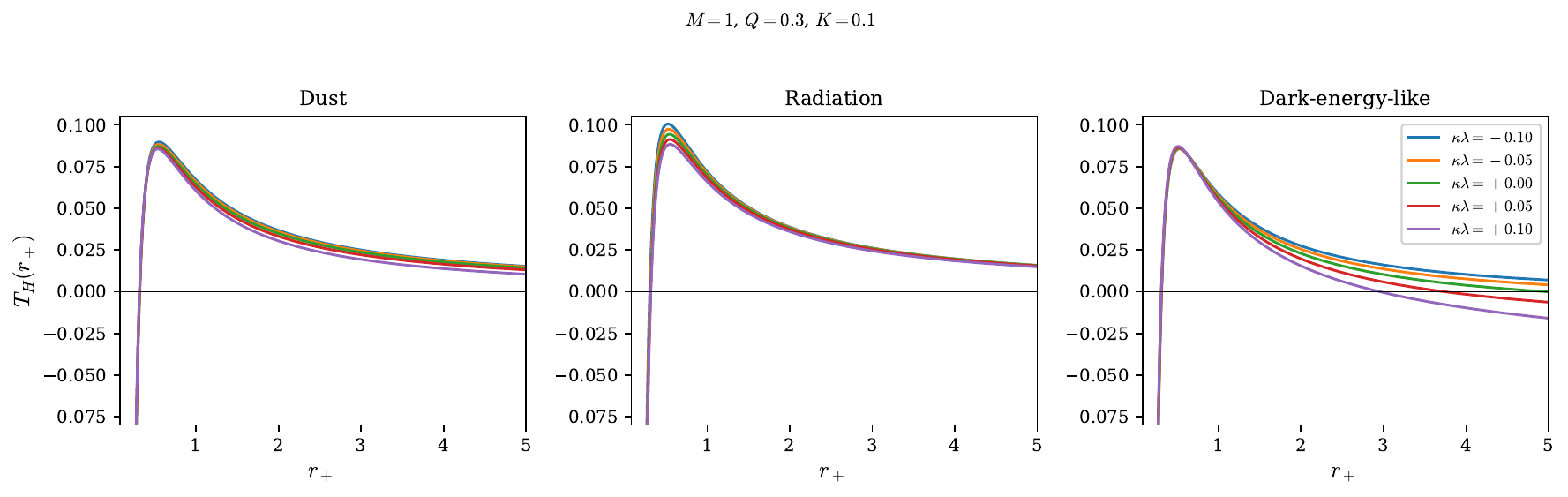}
\caption{\footnotesize Hawking temperature $T_H(r_+)$ from Eq.~\eqref{eq:THawking}, for $M=1$, $Q=0.3$, $K=0.1$, and several values of $\kappa\lambda$, for the dust, radiation, and dark-energy-like sectors.}
\label{fig:THawking}
\end{figure}

The surface gravity $\kappa_{\rm sg}=\tfrac12 f'(r_+)$ gives the Hawking temperature. Eliminating $M$ between $f'(r)=2M/r^2-2Q^2/r^3-Kar^{a-1}$ and the horizon condition $2M/r_+=1+Q^2/r_+^2-Kr_+^a$ yields the closed form
\begin{equation}\label{eq:THawking}
T_H(r_+)=\frac{f'(r_+)}{4\pi}=\frac1{4\pi}\left[\frac1{r_+}-\frac{Q^2}{r_+^3}-K(a+1)\,r_+^{a-1}\right],
\end{equation}
expressed directly in terms of the horizon radius, with $(\lambda,w_2)$ entering only through the exponent $a\equiv a(\lambda,w_2)$ of Eq.~\eqref{eq:exponent_a}. Figure~\ref{fig:THawking} shows $T_H(r_+)$ from Eq.~\eqref{eq:THawking} for $M=1$, $Q=0.3$, $K=0.1$, and the same values of $\kappa\lambda$ used in Sec.~\ref{sec:curvature}
and for Figs.~\ref{fig:THawking}--\ref{fig:CQ_physical} below: in every
sector $T_H$ diverges as $r_+\to0$, crosses zero at the extremal radius where the inner and outer horizons merge, and settles into the familiar $1/(4\pi r_+)$ Schwarzschild-like falloff at large $r_+$; the fluid term shifts the extremal crossing by a modest, sector-dependent amount relative to the bare Reissner--Nordstr\"om value, most visibly for the dark-energy-like sector.

\subsection{Horizon entropy: why \texorpdfstring{$S=A/4$}{S=A/4}, not the Moradpour--Salako/Lobo correction}

\begin{figure}[!htbp]
\centering

\begin{tikzpicture}
\node[inner sep=0pt, anchor=south west] (fig) at (0,0)
{\includegraphics[width=0.62\textwidth]{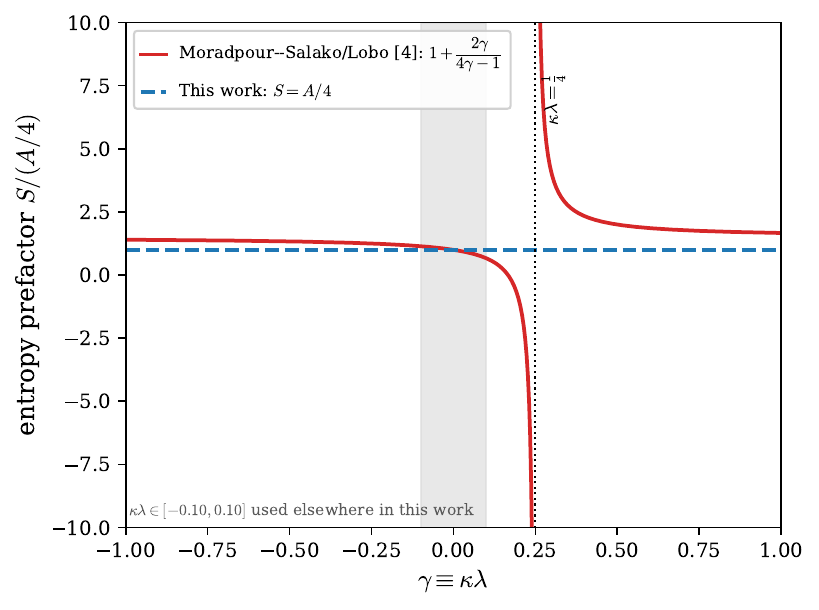}};

\begin{scope}[
    x={(fig.south east)},
    y={(fig.north west)}
]
\node[
    anchor=west,
    inner sep=0pt,
    outer sep=0pt,
] at (0.47,0.905)
{\hyperlink{cite.Moradpour:2016dgp}{\phantom{[24]}}};
\end{scope}

\end{tikzpicture}

\caption{\footnotesize Entropy prefactor $S/(A/4)$ as a function of $\gamma\equiv\kappa\lambda$: the constant value $1$ found in this work (Eq.~\eqref{eq:S_area_law}, dashed blue) versus the Moradpour--Salako/Lobo correction factor $1+2\gamma/(4\gamma-1)$ (solid red), which diverges at $\gamma=1/4$. The shaded band marks the range $\kappa\lambda\in[-0.10,0.10]$ used elsewhere in this work.}
\label{fig:entropy_correction}
\end{figure}

Holding $Q$ and $K$ (hence $a$, hence $\lambda$) fixed and varying only $r_+$, Eq.~\eqref{eq:E_horizon} gives
\begin{equation}
\begin{aligned}
dM=\left[\frac12-\frac{Q^2}{2r_+^2}-\frac{K(a+1)}2\,r_+^{a}\right]dr_+
&=\frac{r_+}2\left[\frac1{r_+}-\frac{Q^2}{r_+^3}-K(a+1)r_+^{a-1}\right]dr_+\\&
=\frac{r_+}2\,4\pi T_H(r_+)\,dr_+,
\end{aligned}
\end{equation}
using Eq.~\eqref{eq:THawking} in the last step. Since $\tfrac{r_+}2\cdot4\pi\,dr_+=2\pi r_+\,dr_+=d(\pi r_+^2)=d(A/4)$ with $A=4\pi r_+^2$, this is \emph{identically}
\begin{equation}\label{eq:first_law_fixedQK}
dM=T_H(r_+)\,d\!\left(\frac A4\right)\qquad\text{for arbitrary }(\lambda,w_2,Q,K),
\end{equation}
with no residual term, in every one of the three equation-of-state sectors and, more generally, for arbitrary $a$. Equation~\eqref{eq:first_law_fixedQK} is the first law at fixed charge and fluid amplitude, $dM=T_H\,dS|_{Q,K}$, and it closes exactly with the ordinary Bekenstein-Hawking entropy~\cite{Bekenstein:1973ur,Bardeen:1973gs}
\begin{equation}\label{eq:S_area_law}
S(r_+)=\frac A4=\pi r_+^2,
\end{equation}
\emph{unmodified by $\kappa\lambda$}. This is to be contrasted with the corrected entropy $S=\big(1+\tfrac{2\gamma}{4\gamma-1}\big)A/4$ of Refs.~\cite{Moradpour:2016dgp,lobo2018thermodynamics} (with $\gamma\equiv\kappa\lambda$ in our notation, cf.\ the Introduction). The discrepancy is not a computational error on either side but a genuine difference in framework, not merely notation: as noted in the Introduction, Refs.~\cite{Moradpour:2016dgp,lobo2018thermodynamics} additionally impose, for consistency with the Newtonian limit of their own ansatz, the constraint $\kappa=\kappa(\gamma)=\tfrac{4\gamma-1}{6\gamma-1}8\pi$ -- in their framework $\kappa$ is itself $\lambda$-dependent, and it is precisely this extra, $\gamma$-dependent rescaling that seeds their correction factor. To make this equivalence an identity rather than a descriptive statement, note that any fixed-$\kappa$ Rastall calculation of the type performed above carries, quite generally, an overall normalization $8\pi/\kappa$ relative to the purely geometric area $A/4$ -- the price of writing the Bekenstein--Hawking relation in units where $\kappa\neq8\pi$. The normalization adopted here, inherited from the charge normalization already fixed in Sec.~\ref{sec:field_eqs} (where $\kappa T^{t\,{\rm EM}}_{\ \ t}=-Q^2/r^4$ holds \emph{irrespective of the value of $\kappa$}), is equivalent to setting this ratio to unity for every $\lambda$, reproducing Eq.~\eqref{eq:S_area_law} identically. Refs.~\cite{Moradpour:2016dgp,lobo2018thermodynamics} instead evaluate the very same ratio at their own Newtonian-limit value $\kappa=\kappa(\gamma)$ recalled above, and a direct substitution reproduces their correction factor exactly,
\begin{equation}\label{eq:kappa_bridge}
\frac{8\pi}{\kappa(\gamma)}=\frac{8\pi}{\frac{4\gamma-1}{6\gamma-1}8\pi}=\frac{6\gamma-1}{4\gamma-1}=1+\frac{2\gamma}{4\gamma-1}.
\end{equation}
Equation~\eqref{eq:kappa_bridge} pins the entire discrepancy on this single substitution, rather than on any additional physical input or computational difference between the two derivations. Here $\kappa$ is held fixed throughout, as already used in normalizing the Maxwell charge in Sec.~\ref{sec:field_eqs} ``irrespective of the value of $\kappa$''. This is the same convention used throughout the solution-generating branch of the Rastall black hole literature from which the present construction descends, including the Kiselev-type solutions of Heydarzade and Darabi \cite{Heydarzade:2017hgp} and their charged and rotating extensions \cite{kumar2021shadows,guo2021shadow}, where $\kappa$ is likewise independent of $\lambda$. $\kappa=\kappa(\gamma)$ is instead specific to the Newtonian-limit analysis of Refs.~\cite{Moradpour:2016dgp,lobo2018thermodynamics} and is restrictive even on its own terms, already excluding $\gamma=1/6,1/4$. Combined with the Cho--Kim condition $p_1=-\rho$ adopted here (already shown in Sec.~\ref{sec:field_eqs} to be exactly the condition enforcing $G^t_{\ t}=G^r_{\ r}$, equivalently $FG=1$, hence $T^t_{\ t}=T^r_{\ r}$), the first law closes on the ordinary area law exactly, as Eq.~\eqref{eq:first_law_fixedQK} shows. This is qualitatively in line with the field-redefinition viewpoint of Visser \cite{Visser:2018} recalled in the Introduction: for matter obeying a genuine equation of state, as is the case here, a fixed-$\kappa$ Rastall construction need not depart from the ordinary Einstein-gravity entropy-area law, unlike constructions that additionally rescale $\kappa$ with $\lambda$. Equation~\eqref{eq:S_area_law} is therefore the entropy used throughout the remainder of this section, while the Moradpour--Salako/Lobo expression recalled in the Introduction is retained only to record the literature value in its own, $\kappa(\gamma)$-dependent framework. This is illustrated in Fig.~\ref{fig:entropy_correction}, which contrasts the constant prefactor $S/(A/4)=1$ found here with the Moradpour--Salako/Lobo correction factor $1+2\gamma/(4\gamma-1)$: the two agree only in the immediate vicinity of $\gamma=0$ and diverge sharply as $\gamma\to1/4^{-}$, precisely because that correction's denominator vanishes there, whereas our own, fixed-$\kappa$ result carries no such pole.

\paragraph*{On the fate of the critical branch $\kappa\lambda=1/4$ in the entropy.} Since $\kappa\lambda=1/4$ is already singled out by the trace relation and by $\rho\equiv0$ (Sec.~\ref{sec:field_eqs}), it is natural to ask whether it leaves a matching signature in the entropy, mirroring the divergent denominator $(4\gamma-1)$ of the Moradpour--Salako/Lobo formula recalled above -- a coincidence that would have furnished a third, independent diagnostic excluding this value. Equation~\eqref{eq:S_area_law} shows that it does not: because $S(r_+)=A/4$ holds identically for every $(\lambda,w_2,Q,K)$, with no residual $\kappa\lambda$-dependent factor appearing at any stage of its derivation, the entropy is simply insensitive to $\kappa\lambda$ throughout -- it neither diverges nor is otherwise singled out at $\kappa\lambda=1/4$. This three-diagnostic coincidence therefore does not materialize in the present, fixed-$\kappa$ construction: the divergent denominator of Refs.~\cite{Moradpour:2016dgp,lobo2018thermodynamics} is an artifact of their $\kappa=\kappa(\gamma)$ rescaling, not a generic feature of Rastall horizon thermodynamics, and the entropy offers no additional, independent confirmation of the exceptional status of $\kappa\lambda=1/4$ already established in Sec.~\ref{sec:field_eqs}.

As a consistency check anticipating the first law with varying charge, note that $\partial M/\partial Q|_{r_+,K}=Q/r_+$ at fixed $r_+,K$: this reproduces $\Phi(r_+)=Q/r_+$, already argued on independent grounds in Sec.~\ref{sec:field_eqs} to be $\lambda$-independent.

\subsection{The work term conjugate to \texorpdfstring{$K$}{K}, and the full first law}

Holding instead $r_+$ and $Q$ fixed and varying $K$ in Eq.~\eqref{eq:E_horizon} gives directly the work term conjugate to $K$,
\begin{equation}\label{eq:A_K}
\mathcal{A}(r_+,\lambda,w_2)\equiv\frac{\partial M}{\partial K}\bigg|_{r_+,Q}=-\frac12\,r_+^{\,a+1},
\end{equation}
so that, combined with $T_H\,dS$ from Eq.~\eqref{eq:first_law_fixedQK} and $\Phi\,dQ=(Q/r_+)\,dQ$ above, the complete first law
\begin{equation}\label{eq:first_law_full}
dM=T_H(r_+)\,dS+\Phi(r_+)\,dQ+\mathcal{A}(r_+,\lambda,w_2)\,dK
\end{equation}
holds identically for every $(\lambda,w_2)$: $M(r_+,Q,K)$ in Eq.~\eqref{eq:E_horizon} is, by construction, an explicit, single-valued function of its three independent arguments, and Eq.~\eqref{eq:first_law_full} is nothing but its total differential, regrouped term by term using Eqs.~\eqref{eq:THawking}, \eqref{eq:E_horizon}, and~\eqref{eq:A_K}.

\paragraph*{A caveat on the exponent's $\lambda$-dependence.} Equation~\eqref{eq:first_law_full} holds at \emph{fixed} $(\lambda,w_2)$, i.e.\ at fixed $a\equiv a(\lambda,w_2)$: only $(r_+,Q,K)$ -- equivalently $(M,Q,K)$ -- are varied, while $\lambda$ and $w_2$ are held fixed as parameters of the gravity theory and of the matter sector. This matters because $K$ enters $M(r_+)$ in two structurally different ways: directly, through its own coefficient in Eq.~\eqref{eq:E_horizon}, and indirectly, through the exponent $a(\lambda,w_2)$ that would multiply $\ln r_+$ were $r_+^{a+1}$ expanded in $\lambda$. Only the first effect is activated here, since $\lambda$ is held fixed throughout the differentiation defining $\mathcal{A}$ in Eq.~\eqref{eq:A_K}; Eq.~\eqref{eq:first_law_full} is therefore the complete first law used in what follows.

\subsection{Heat capacity and local stability}

The relevant local-stability diagnostic at fixed $Q$ and $K$ is the specific heat
\begin{equation}\label{eq:CQ_def}
C_Q\equiv T_H\left(\frac{\partial S}{\partial T_H}\right)_{Q,K}=T_H\,\frac{dS/dr_+}{dT_H/dr_+},
\end{equation}
the black hole being locally thermodynamically stable for $C_Q>0$ and unstable for $C_Q<0$; in keeping with the scope stated above, we examine only this sign, without extracting critical exponents or a phase diagram. Differentiating $S=\pi r_+^2$ and Eq.~\eqref{eq:THawking},
\begin{equation}
\frac{dS}{dr_+}=2\pi r_+,\qquad
\frac{dT_H}{dr_+}=\frac1{4\pi r_+^4}\Big[-r_+^2+3Q^2-K(a^2-1)\,r_+^{a+2}\Big],
\end{equation}
so that Eq.~\eqref{eq:CQ_def}, together with Eq.~\eqref{eq:THawking} rewritten as $4\pi T_H=\big[r_+^2-Q^2-K(a+1)r_+^{a+2}\big]/r_+^3$, collapses to the closed form
\begin{equation}\label{eq:CQ_closed}
C_Q(r_+)=\frac{2\pi r_+^2\Big[r_+^2-Q^2-K(a+1)\,r_+^{a+2}\Big]}{3Q^2-r_+^2-K(a^2-1)\,r_+^{a+2}},
\end{equation}
with $a\equiv a(\lambda,w_2)$ as throughout this section. Two limits check Eq.~\eqref{eq:CQ_closed} immediately: at $Q=K=0$ it reduces to $C_Q=-2\pi r_+^2=-8\pi M^2$, the familiar, always-negative Schwarzschild result ($r_+=2M$); at $K=0$ alone it reduces to the standard Reissner--Nordstr\"om specific heat $C_Q=2\pi r_+^2(r_+^2-Q^2)/(3Q^2-r_+^2)$, with its well-known divergence at the Davies point~\cite{Davies:1977bgr} $r_+=\sqrt3\,Q$.

\begin{figure}[!htbp]
\centering
\includegraphics[width=\textwidth]{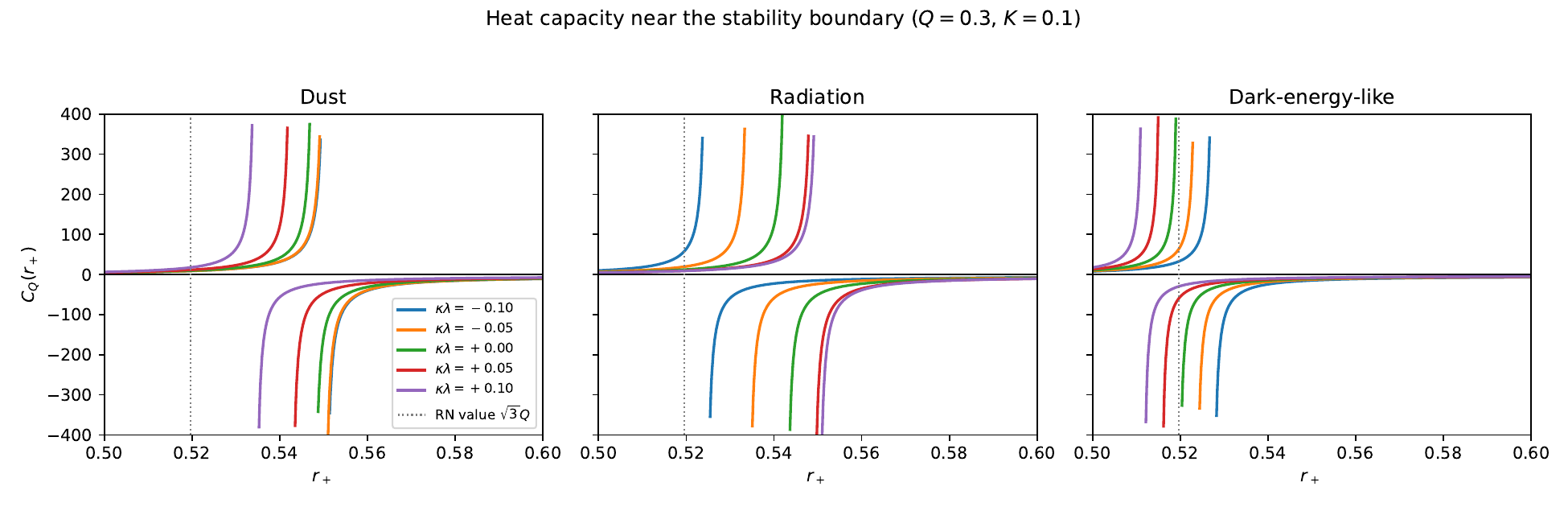}
\caption{\footnotesize $C_Q(r_+)$ near the stability boundary for $Q=0.3$, $K=0.1$, and several values of $\kappa\lambda$, for the dust, radiation, and dark-energy-like sectors. The dotted vertical line marks the bare Reissner--Nordstr\"om Davies radius $\sqrt3\,Q$; the generalized Davies radius $r_D(\lambda,w_2)$ is displaced from it by a few percent, in opposite directions for the dust/dark-energy-like and radiation sectors.}
\label{fig:CQ_near}
\end{figure}

\paragraph*{Shift of the stability boundary.} Both the numerator and the denominator of Eq.~\eqref{eq:CQ_closed} acquire an extra, fluid-sourced term relative to Reissner--Nordstr\"om, $-K(a+1)r_+^{a+2}$ and $-K(a^2-1)r_+^{a+2}$ respectively. The zero of the denominator -- a generalized Davies radius $r_D(\lambda,w_2;Q,K)$ -- is transcendental in $r_+$ for generic $\lambda$, just as the horizon equation itself (Sec.~\ref{sec:curvature}), and must be located numerically. Doing so for the same illustrative values used throughout this paper, $Q=0.3$ and $K=0.1$, over $\kappa\lambda\in[-0.10,0.10]$, gives a modest, sector-dependent shift away from the bare Reissner--Nordstr\"om value $r_D|_{K=0}=\sqrt3\,Q\simeq0.5196$: $r_D$ decreases monotonically with $\kappa\lambda$ for dust (from $0.5503$ to $0.5345$) and for the dark-energy-like sector (from $0.5275$ to $0.5115$), while it increases monotonically for radiation (from $0.5246$ to $0.5501$), as shown in Fig.~\ref{fig:CQ_near}. In all three sectors the shift stays within a few percent of the Reissner--Nordstr\"om value over this range of $\kappa\lambda$, so $\lambda$ and $K$ perturb the location of the stability boundary without altering its qualitative, pole-type character.

\begin{figure}[!htbp]
\centering
\includegraphics[width=0.62\textwidth]{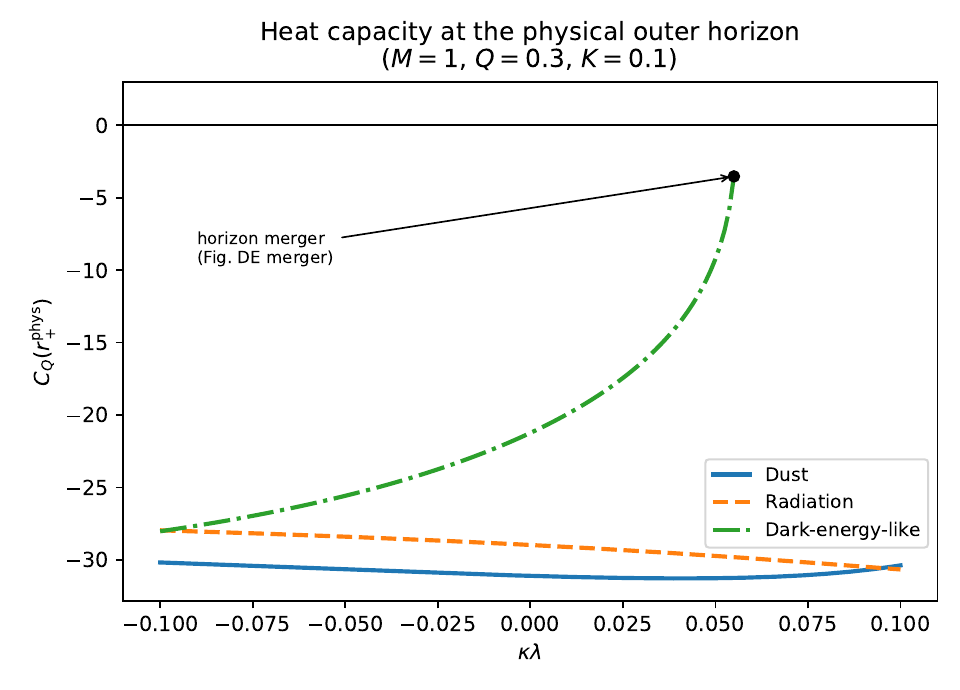}
\caption{\footnotesize Heat capacity $C_Q$ at the physical outer horizon as a function of $\kappa\lambda$, for $M=1$, $Q=0.3$, $K=0.1$, for the dust, radiation, and dark-energy-like sectors. $C_Q$ remains negative throughout for all three sectors; the dark-energy-like curve terminates where the outer and cosmological-type horizons merge and disappear (cf.\ Sec.~\ref{sec:curvature}).}
\label{fig:CQ_physical}
\end{figure}

For the fiducial mass used in Sec.~\ref{sec:curvature} ($M=1$,
together with the same $Q=0.3$, $K=0.1$), the physical outer horizon lies
far beyond $r_D$ in every sector, so that $C_Q<0$ throughout, consistent with Schwarzschild and with a comparably sized Reissner--Nordstr\"om black hole: over $\kappa\lambda\in[-0.10,0.10]$, $C_Q$ ranges from $-30.2$ to $-31.3$ for dust and from $-28.0$ to $-30.7$ for radiation. The dark-energy-like sector carries the same sign throughout the range where a genuine outer horizon still exists, but with a visibly different trend: $C_Q$ rises from $-28.0$ at $\kappa\lambda=-0.10$ to $-9.2$ at $\kappa\lambda=0.05$, approaching zero (without crossing it) as $\kappa\lambda$ approaches the horizon-merger threshold already identified in
Sec.~\ref{sec:curvature}; at $\kappa\lambda=0.10$ itself the outer and cosmological horizons have already merged and disappeared, so no outer-horizon $C_Q$ is defined there, as shown in Fig.~\ref{fig:CQ_physical}. In every case, the $\lambda$- and $K$-dependent shift of $r_D$ computed above displaces the stability boundary itself, but -- for black holes of this size -- does not change the sign of $C_Q$ at the physical horizon; a qualitative change would require a near-extremal configuration with $r_+$ comparable to $r_D$, which we do not pursue further here. For completeness, the additional, large-$r$ cosmological-type horizon found
throughout the dark-energy-like sector's admissible window -- up to the
horizon-merger threshold $\kappa\lambda_\ast\simeq0.056$ identified in
Sec.~\ref{sec:curvature}, not merely for $\kappa\lambda\lesssim0$ -- carries $C_Q>0$ there (e.g.\ $C_Q\simeq151$ at $\kappa\lambda=0$, where $r_c\simeq7.26$), consistent with the positive specific heat generically associated with a de-Sitter-like horizon; we do not explore this further, in keeping with the scope of this section.

\subsection{Smarr formula}

\begin{figure}[!htbp]
\centering
\begin{tikzpicture}
  \node[inner sep=0pt, anchor=south west] (fig) at (0,0)
    {\includegraphics[width=\textwidth]{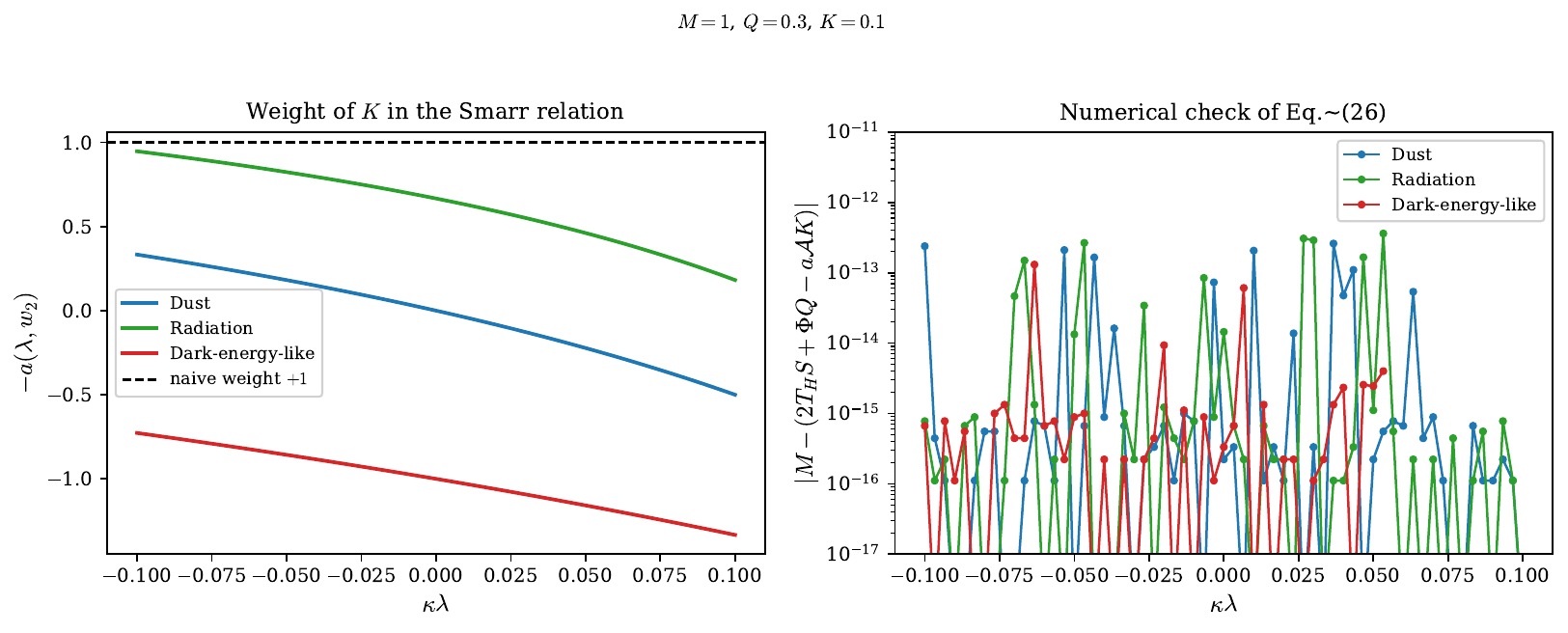}};

  \begin{scope}[
      x={(fig.south east)},
      y={(fig.north west)}
  ]
    \node[anchor=west, inner sep=0pt, outer sep=0pt] at (0.85,0.8)
      {\hyperref[eq:smarr]{\phantom{(56)}}};
  \end{scope}
\end{tikzpicture}
\caption{\footnotesize Left: the Smarr weight $-a(\lambda,w_2)$ of the fluid amplitude $K$ compared with the naive unit weight $+1$. Right: numerical residual of the Smarr identity, Eq.~\eqref{eq:smarr}, evaluated at the physical outer horizon for $M=1$, $Q=0.3$, $K=0.1$; the residual sits at the floor of double-precision arithmetic throughout, confirming that Eq.~\eqref{eq:smarr} is an exact identity and not an approximation.}
\label{fig:smarr_check}
\end{figure}

As a global consistency check on the first law, Eq.~\eqref{eq:first_law_full}, we verify a Smarr-type relation~\cite{Smarr:1973}. Equation~\eqref{eq:E_horizon} shows that $M(r_+,Q,K)$ is a homogeneous function of $(r_+,Q,K)$ of degree one under the \emph{weighted} scaling $r_+\to\xi r_+$, $Q\to\xi Q$, $K\to\xi^{-a}K$: the charge $Q$ carries its usual unit weight (the same as $r_+$), while the fluid amplitude $K$ necessarily carries the $a$-dependent weight $-a$, fixed by requiring the fluid term $Kr_+^{a+1}$ in Eq.~\eqref{eq:E_horizon} to scale as $\xi^1$ together with every other term. Euler's theorem for a weighted-homogeneous function of degree one,
\begin{equation}
M=w_{r_+}\,r_+\frac{\partial M}{\partial r_+}+w_Q\,Q\frac{\partial M}{\partial Q}+w_K\,K\frac{\partial M}{\partial K},\qquad w_{r_+}=w_Q=1,\quad w_K=-a,
\end{equation}
together with $r_+\,\partial M/\partial r_+|_{Q,K}=2T_HS$ (from Eq.~\eqref{eq:first_law_fixedQK}, since $dS=2\pi r_+\,dr_+$), $\partial M/\partial Q|_{r_+,K}=\Phi$, and $\partial M/\partial K|_{r_+,Q}=\mathcal{A}$ of Eq.~\eqref{eq:A_K}, gives the Smarr formula
\begin{equation}\label{eq:smarr}
M=2\,T_H\,S+\Phi\,Q-a\,\mathcal{A}\,K.
\end{equation}
The coefficient of the $\mathcal{A}K$ term is $-a(\lambda,w_2)$, not $+1$: the naive, textbook-style guess $M=2T_HS+\Phi Q+\mathcal{A}K$ (which would hold only if $K$ scaled with the same unit weight as $Q$) is \emph{not} an identity of this solution for generic $a$, as we have verified by direct substitution of Eqs.~\eqref{eq:E_horizon}--\eqref{eq:A_K} into both sides for arbitrary $(r_+,Q,K,a)$: Eq.~\eqref{eq:smarr} holds exactly, while the naive form generically does not. The discrepancy is a direct, scaling-level manifestation of the same $a(\lambda,w_2)$-dependence already responsible for the $\lambda$-$K$ coupling discussed above: the fluid amplitude $K$ is simply not a unit-weight charge like $Q$, except at the single value $a=-1$ -- precisely the degenerate, logarithmic branch of Sec.~\ref{sec:field_eqs} -- where $-a=1$ and Eq.~\eqref{eq:smarr} reduces to the naive form. Equation~\eqref{eq:smarr} holds, by construction, for every $(\lambda,w_2,Q,K,r_+)$, and supplies exactly the single-line algebraic check on the first law that a Smarr relation is meant to provide. Figure~\ref{fig:smarr_check} illustrates this: the left panel shows $-a(\lambda,w_2)$ departing visibly from the naive unit weight over the admissible range $\kappa\lambda\in[-0.10,0.10]$ for all three sectors, confirming that the naive form is generically wrong here; the right panel confirms, by direct numerical evaluation of Eqs.~\eqref{eq:E_horizon}--\eqref{eq:A_K} and~\eqref{eq:smarr} at the physical outer horizon, that the residual $M-(2T_HS+\Phi Q-a\mathcal{A}K)$ vanishes to numerical (machine) precision for every sector and every $\kappa\lambda$ considered, rather than merely being small.

\subsection{Helmholtz free energy and global stability}

\begin{figure}[!htbp]
\centering
\includegraphics[width=0.62\textwidth]{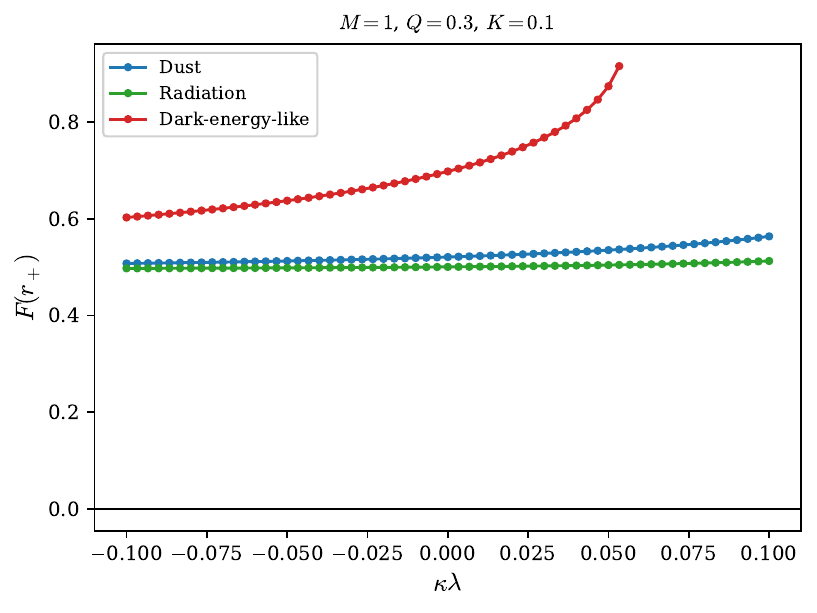}
\caption{\footnotesize Helmholtz free energy $F(r_+)$, Eq.~\eqref{eq:F_closed}, at the physical outer horizon as a function of $\kappa\lambda$, for $M=1$, $Q=0.3$, $K=0.1$, for the dust, radiation, and dark-energy-like sectors. $F$ remains positive throughout; the dark-energy-like curve terminates where the outer and cosmological-type horizons merge and disappear (cf.\ Sec.~\ref{sec:curvature}).}
\label{fig:helmholtz}
\end{figure}

At fixed $Q$ and $K$, the Helmholtz free energy $F\equiv M-T_HS$ complements the local diagnostic of the previous subsections with a global one: the configuration is thermodynamically favored relative to the reference (hot flat space) background whenever $F<0$. Using Eqs.~\eqref{eq:E_horizon}, \eqref{eq:THawking}, and~\eqref{eq:S_area_law}, $F$ collapses to the closed form
\begin{equation}\label{eq:F_closed}
F(r_+)=\frac14\left[r_++\frac{3Q^2}{r_+}-K(1-a)\,r_+^{a+1}\right],
\end{equation}
which correctly reduces to $F=r_+/4=M/2$ at $Q=K=0$ (the standard Schwarzschild result) and to $F=(r_++3Q^2/r_+)/4$ at $K=0$ (the standard Reissner--Nordstr\"om result). Evaluating Eq.~\eqref{eq:F_closed} at the physical outer horizon for the same fiducial parameters as Fig.~\ref{fig:CQ_physical} ($M=1$, $Q=0.3$, $K=0.1$) gives $F>0$ throughout the admissible range of $\kappa\lambda$ and for all three sectors ($F$ rising from $0.50$ to $0.56$ for dust and from $0.50$ to $0.51$ for radiation as $\kappa\lambda$ runs from $-0.10$ to $0.10$, and from $0.60$ at $\kappa\lambda=-0.10$ to $0.87$ at $\kappa\lambda=0.05$ for the dark-energy-like sector), as shown in Fig.~\ref{fig:helmholtz}. (The dark-energy-like values are evaluated at the same reference point already used above for $C_Q\to-9.2$ and $R_W\to0.52$, rather than at the merger threshold $\kappa\lambda_\ast$ itself, where $F\simeq0.998$.) This is consistent with, and never contradicts, the local instability ($C_Q<0$) already found at this horizon in Fig.~\ref{fig:CQ_physical}: for a black hole this far from extremality, both the local and the global diagnostics agree that the configuration is thermodynamically disfavored relative to evaporation towards flat space, in the same way as for ordinary Schwarzschild and Reissner--Nordstr\"om black holes of comparable size.

\subsection{Second law}

Finally, since $S(r_+)=\pi r_+^2$ in Eq.~\eqref{eq:S_area_law} is a strictly increasing, positive-definite function of the horizon radius with unit coefficient, $dS=2\pi r_+\,dr_+\geq0$ for any classical process in which the horizon area does not decrease ($dr_+\geq0$), so the second law is respected automatically, for every $(\lambda,w_2,Q,K)$ in this construction, with no additional restriction on $\kappa\lambda$. This is not guaranteed for the imported, corrected entropy $S=(1+2\gamma/(4\gamma-1))A/4$ of Refs.~\cite{Moradpour:2016dgp,lobo2018thermodynamics} recalled in the Introduction, whose prefactor itself turns negative for $0<\gamma<1/4$; the plain area law derived in this section, Eq.~\eqref{eq:S_area_law}, is therefore not only better justified at fixed $\kappa$ (as shown above) but also manifestly compatible with the second law throughout the physically admissible range of $\kappa\lambda$, with no caveat required.

\section{Thermodynamic (Ruppeiner and Weinhold) Geometry}\label{sec:ruppeiner}

As a further, independent probe of the local thermodynamic structure already
investigated through $C_Q$ (Sec.~\ref{sec:thermo}) and $F$ above, we construct
the Weinhold~\cite{Weinhold:1975} and Ruppeiner~\cite{Ruppeiner:1979,Ruppeiner:1995} thermodynamic geometry of the solution and compute its
scalar curvature. Since $C_Q\equiv T(\partial S/\partial T)_{Q,K}$ is itself a
response function on the two-dimensional slice of the state space in which
$Q$ and $K$ are held fixed in turn while $S$ is varied (Eq.~\eqref{eq:CQ_def}),
the natural and least redundant construction is the two-dimensional geometry
on $(S,Q)$ at \emph{fixed} $K$ (equivalently, fixed $a$): the Weinhold metric
$g^W_{ij}=\partial^2M/\partial X^i\partial X^j$, $X^i\in\{S,Q\}$, built from the
closed-form mass function $M(r_+,Q,K)$ of Eq.~\eqref{eq:E_horizon}, and the
conformally related Ruppeiner metric $g^R_{ij}=g^W_{ij}/T_H$. Using
Eqs.~\eqref{eq:E_horizon} and~\eqref{eq:THawking}, the Hessian of $M(S,Q)$ --
with $S=\pi r_+^2$ -- collapses to the remarkably compact form
\begin{equation}\label{eq:ruppeiner_metric}
g^R_{SS}=\frac{3Q^2-r_+^2-K(a^2-1)r_+^{a+2}}{2\pi r_+^2\,\Delta_1(r_+)},
\qquad
g^R_{SQ}=-\frac{2Q}{\Delta_1(r_+)},
\qquad
g^R_{QQ}=\frac{4\pi r_+^2}{\Delta_1(r_+)},
\end{equation}
where
\begin{equation}\label{eq:Delta1}
\Delta_1(r_+)\equiv r_+^2-Q^2-K(a+1)r_+^{a+2}=4\pi r_+^3\,T_H(r_+)
\end{equation}
is, up to the positive factor $4\pi r_+^3$, exactly the Hawking temperature of
Eq.~\eqref{eq:THawking}. Comparing Eq.~\eqref{eq:ruppeiner_metric} with the
closed-form heat capacity of Eq.~\eqref{eq:CQ_closed} shows the exact identity
\begin{equation}\label{eq:gSS_CQ}
g^R_{SS}=\frac{1}{C_Q(r_+)},
\end{equation}
a model-independent consequence of $g^W_{SS}=\partial T_H/\partial S|_{Q,K}$
together with the definition of $C_Q$, and a useful internal cross-check of
both calculations. Equation~\eqref{eq:gSS_CQ} already signals that the
generalized Davies radius $r_D$ of Sec.~\ref{sec:thermo} -- where $C_Q$
\emph{diverges} -- is instead the locus where the single metric component
$g^R_{SS}$ \emph{vanishes}; since the off-diagonal component $g^R_{SQ}$ is
generically non-zero there, the full metric remains non-degenerate at $r_D$,
and nothing a priori forces the scalar curvature to be singular at that point.

\paragraph*{The Weinhold metric.} Equation~\eqref{eq:ruppeiner_metric} was obtained directly from the Hessian of $M(S,Q)$, so the Weinhold metric $g^W_{ij}=T_H\,g^R_{ij}$ is already implicit in its derivation; it is nonetheless worth recording explicitly, since it is the parent object from which Eq.~\eqref{eq:ruppeiner_metric} descends by the conformal rescaling $T_H=\Delta_1(r_+)/4\pi r_+^3$ of Eq.~\eqref{eq:Delta1}. Multiplying each component of Eq.~\eqref{eq:ruppeiner_metric} by $T_H$, every factor of $\Delta_1$ cancels identically, leaving
\begin{equation}\label{eq:weinhold_metric}
g^W_{SS}=\frac{3Q^2-r_+^2-K(a^2-1)r_+^{a+2}}{8\pi^2r_+^5},
\qquad
g^W_{SQ}=-\frac{Q}{2\pi r_+^3},
\qquad
g^W_{QQ}=\frac{1}{r_+}.
\end{equation}
In contrast with Eq.~\eqref{eq:ruppeiner_metric}, none of the three components of Eq.~\eqref{eq:weinhold_metric} carries a pole at the extremal/Nariai-type horizon $\Delta_1=0$: the Weinhold metric is perfectly regular wherever $T_H=0$, and it is only the conformal factor $T_H^{-1}$ relating it to $g^R_{ij}$ that manufactures the extremal divergence of the Ruppeiner metric. Equation~\eqref{eq:weinhold_metric} reproduces, as a check, the Schwarzschild and Reissner--Nordstr\"om Weinhold metrics at $Q=K=0$ and $K=0$ respectively, and the off-diagonal component $g^W_{SQ}=-Q/2\pi r_+^3$ encodes, via $g^W_{SQ}=\partial\Phi/\partial S|_{Q,K}$, the same electric potential $\Phi(r_+)=Q/r_+$ already used in Sec.~\ref{sec:thermo}.

\paragraph*{Ruppeiner scalar curvature.} Carrying out the standard two-dimensional
curvature construction (Christoffel
symbols, Riemann and Ricci tensors, and the scalar contraction $R_{\rm
Rup}=g^{R\,ij}R^R_{ij}$) directly on Eq.~\eqref{eq:ruppeiner_metric} gives, for
every $(\lambda,w_2,Q,K)$, the closed form
\begin{equation}\label{eq:Rrup_closed}
R_{\rm Rup}(r_+)=\frac{K\,a(a+1)\,r_+^{a}\,P(r_+)}
{4\pi\,\Delta_1(r_+)\,\Delta_2(r_+)^2},
\end{equation}
with $\Delta_1$ as in Eq.~\eqref{eq:Delta1},
\begin{equation}\label{eq:Delta2}
\Delta_2(r_+)\equiv r_+^2-Q^2+K(a^2-1)r_+^{a+2},
\end{equation}
and
\begin{equation}\label{eq:Rrup_P}
\begin{aligned}
P(r_+)&\equiv(a+1)\Big\{a(a^2-1)K^2r_+^{4+2a}
+K r_+^{2+a}\big[a(a+1)r_+^2-(a-1)(a+6)Q^2\big]\Big\}\\&+6Q^2\big(Q^2-r_+^2\big).
\end{aligned}
\end{equation}
Equation~\eqref{eq:Rrup_closed} passes a sharp internal check: since every
term in the numerator carries an overall factor of $K$, the curvature
vanishes identically in the uncharged-fluid limit $K\to0$ for every
$(Q,r_+)$, i.e.\ the Ruppeiner geometry of the bare, charged Rastall solution
is exactly \emph{flat}. This reproduces, within the present fixed-$\kappa$
construction, the well-known flatness of the Ruppeiner geometry of the
Reissner--Nordstr\"om black hole, and shows that \emph{all} of the non-trivial
thermodynamic curvature found below is sourced by the Cho--Kim fluid itself,
not by the charge or by the Rastall coupling in isolation.

\begin{figure}[!htbp]
\centering
\includegraphics[width=\textwidth]{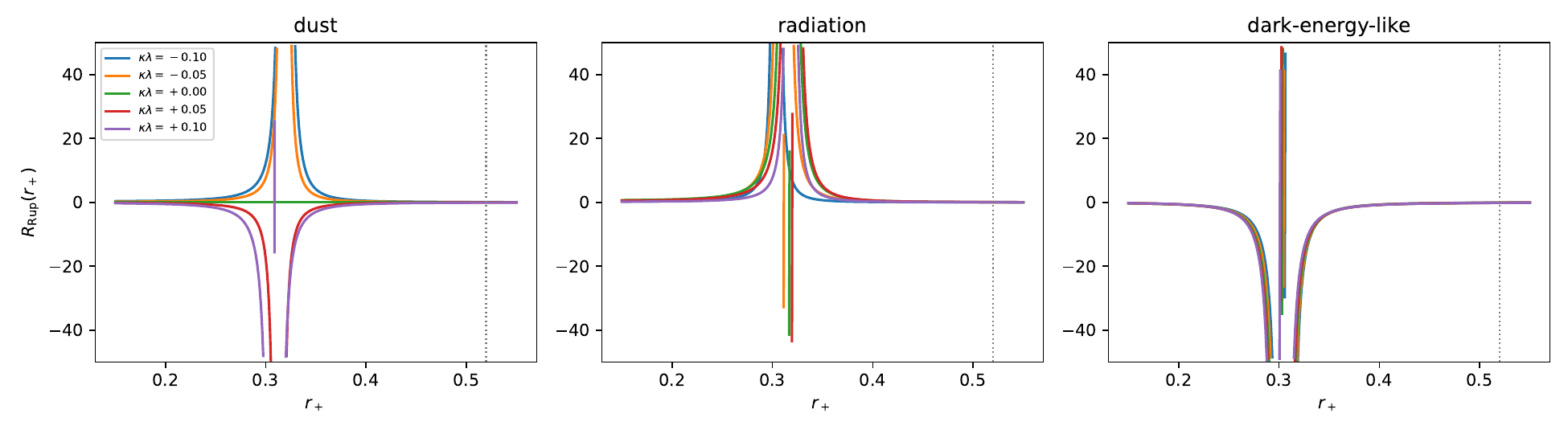}
\caption{\footnotesize Ruppeiner scalar curvature $R_{\rm Rup}(r_+)$ near its
own singular locus $\Delta_2=0$, for $Q=0.3$, $K=0.1$, and several values of
$\kappa\lambda$, for the dust, radiation, and dark-energy-like sectors. The
dotted vertical line marks the (unrelated) bare Reissner--Nordstr\"om Davies radius $\sqrt3\,Q$, as in Fig.~\ref{fig:weinhold_near}.}
\label{fig:ruppeiner_near}
\end{figure}

\paragraph*{Relation to the generalized Davies radius.} Equation~\eqref{eq:Rrup_closed}
shows that $R_{\rm Rup}$ is singular on two loci: the extremal horizon
$\Delta_1=0$ (where $T_H=0$, as usual for Ruppeiner-type metrics built from
$1/T_H$), and the new locus $\Delta_2=0$, a double pole. Neither coincides
with the Davies radius $r_D$ -- the zero of $3Q^2-r_+^2-K(a^2-1)r_+^{a+2}$,
Eq.~\eqref{eq:CQ_closed} -- except by the accidental coincidence
$\Delta_1=\Delta_2$ at $a=0$. We verified this numerically for the same
fiducial values used throughout this paper ($Q=0.3$, $K=0.1$,
$\kappa\lambda\in[-0.10,0.10]$): for the dust, radiation, and dark-energy-like
sectors, $r_D$ runs over $0.550\to0.535$, $0.525\to0.550$, and
$0.528\to0.512$ respectively (reproducing the values already quoted in
Sec.~\ref{sec:thermo}), while the new locus $\Delta_2=0$ sits instead at
$r_\Delta\simeq0.31$--$0.32$ in every sector -- close to, but generically
distinct from, the extremal radius itself, and well separated from $r_D$.
Figure~\ref{fig:ruppeiner_near} makes this explicit: for $M=1$, $Q=0.3$,
$K=0.1$, the curvature spikes cluster tightly around $r_+\simeq0.3$ in all
three sectors, far from the dotted line marking the bare Reissner--Nordstr\"om Davies radius $\sqrt3\,Q$. We conclude that, for
this solution, the Ruppeiner curvature and the specific-heat divergence probe
genuinely different features of the thermodynamic state space, rather than
coinciding as they do in some simpler (single-charge) models.

\begin{figure}[!htbp]
\centering
\includegraphics[width=\textwidth]{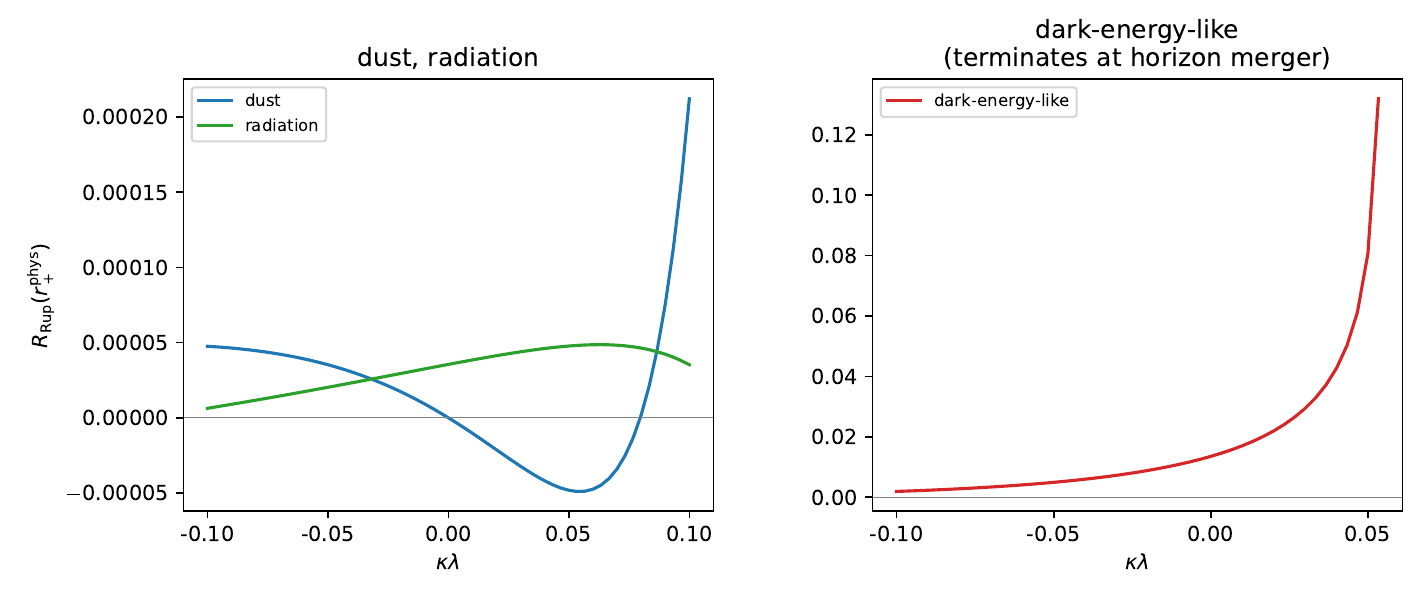}
\caption{\footnotesize Ruppeiner scalar curvature at the physical outer
horizon as a function of $\kappa\lambda$, for $M=1$, $Q=0.3$, $K=0.1$. Left:
dust and radiation, both small in magnitude and changing sign within the
admissible range. Right: the dark-energy-like sector, which diverges as the
horizon-merger threshold $\kappa\lambda_\ast\simeq0.056$ of
Sec.~\ref{sec:curvature} is approached.}
\label{fig:ruppeiner_physical}
\end{figure}

\paragraph*{Curvature at the physical outer horizon.} Evaluating
Eq.~\eqref{eq:Rrup_closed} at the same astrophysically-sized outer horizon
used for Figs.~\ref{fig:CQ_physical} and~\ref{fig:helmholtz} ($M=1$, $Q=0.3$,
$K=0.1$), $R_{\rm Rup}$ is smooth throughout the admissible range of
$\kappa\lambda$ for the dust and radiation sectors, changing sign near
$\kappa\lambda=0$ in both; the two differ, however, in magnitude: for
radiation $|R_{\rm Rup}|\lesssim5\times10^{-5}$ throughout, while for dust
it stays comparably small over most of the window but grows toward its
upper edge, reaching $R_{\rm Rup}\simeq+2.1\times10^{-4}$ at
$\kappa\lambda=0.10$ -- consistent with the onset, in that same regime, of
the additional, large-$r$ cosmological-type horizon identified for dust in
Sec.~\ref{sec:curvature}. Both sectors remain consistent with a
near-trivial microstructure far from either singular
locus. The dark-energy-like sector instead grows monotonically and
diverges as $\kappa\lambda\to\kappa\lambda_\ast\simeq0.056$
(Fig.~\ref{fig:ruppeiner_physical}): this is not an independent feature of
the Ruppeiner geometry but the same horizon-merger threshold identified in
Sec.~\ref{sec:curvature}, since the merging outer and cosmological-type
horizons coincide exactly where $T_H\to0$, i.e.\ at $\Delta_1\to0$ in
Eq.~\eqref{eq:Rrup_closed}. The thermodynamic geometry thus furnishes an
independent geometric confirmation of the same Nariai-type degeneracy already
diagnosed through the horizon structure and the heat capacity.

\begin{figure}[!htbp]
\centering
\includegraphics[width=\textwidth]{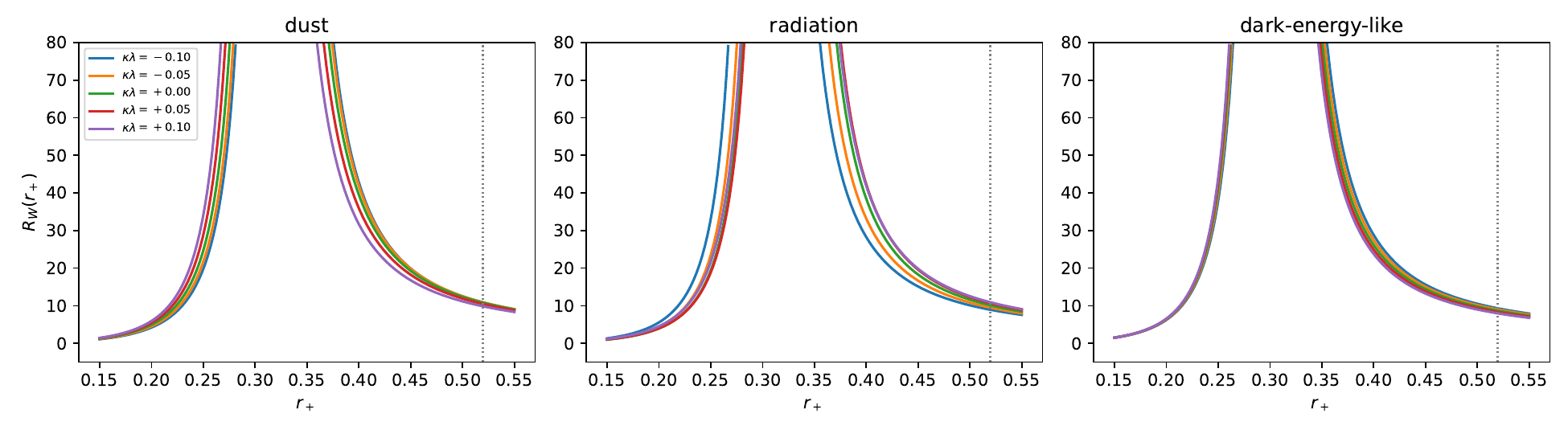}
\caption{\footnotesize Weinhold scalar curvature $R_W(r_+)$ near its
singular locus $\Delta_2=0$, Eq.~\eqref{eq:RW_closed}, for $Q=0.3$, $K=0.1$, and several values of
$\kappa\lambda$, for the dust, radiation, and dark-energy-like sectors. The
dotted vertical line marks the (unrelated) bare Reissner--Nordstr\"om Davies radius $\sqrt3\,Q$, as in Fig.~\ref{fig:ruppeiner_near}; curves for all five values of $\kappa\lambda$ are nearly indistinguishable on this scale.}
\label{fig:weinhold_near}
\end{figure}

\paragraph*{Weinhold scalar curvature.} Repeating the same two-dimensional curvature construction directly on the Weinhold metric, Eq.~\eqref{eq:weinhold_metric}, gives the closed form
\begin{equation}\label{eq:RW_closed}
R_W(r_+)=\frac{r_+\Big[2r_+^2-K(a-2)(a^2-1)\,r_+^{a+2}\Big]}{\Delta_2(r_+)^2},
\end{equation}
with $\Delta_2$ exactly as in Eq.~\eqref{eq:Delta2}. Three features distinguish Eq.~\eqref{eq:RW_closed} from its Ruppeiner counterpart, Eq.~\eqref{eq:Rrup_closed}:

(i) \emph{No extremal pole.} Unlike $R_{\rm Rup}$, Eq.~\eqref{eq:RW_closed} carries no factor of $\Delta_1$ in the denominator, hence no pole at the extremal/Nariai-type horizon $\Delta_1=0$ -- a direct consequence of the cancellation already noted below Eq.~\eqref{eq:weinhold_metric}. The only singular locus of $R_W$ is $\Delta_2=0$, the same locus already identified for $R_{\rm Rup}$ above, at $r_\Delta\simeq0.31$--$0.32$ for the fiducial parameters used throughout this paper, as shown in Fig.~\ref{fig:weinhold_near}: comparing with Fig.~\ref{fig:ruppeiner_near}, the double pole at $\Delta_2=0$ is unchanged in location and character, but the additional, extremal-horizon structure that Fig.~\ref{fig:ruppeiner_near} would acquire once $\Delta_1=0$ enters the plotted range is simply absent here.

(ii) \emph{No charge dependence in the numerator.} The numerator of Eq.~\eqref{eq:RW_closed} is independent of $Q$: the charge enters $R_W$ only through $\Delta_2(r_+)$ in the denominator, whereas $R_{\rm Rup}$ depends on $Q$ both through $\Delta_2$ and through the polynomial $P(r_+)$ of Eq.~\eqref{eq:Rrup_P}.

(iii) \emph{Not flat at $K=0$.} In contrast with $R_{\rm Rup}$, which vanishes identically in the bare-charge limit $K\to0$, the Weinhold curvature does not: Eq.~\eqref{eq:RW_closed} reduces to
\begin{equation}
R_W\big|_{K=0}=\frac{2r_+^3}{(r_+^2-Q^2)^2},
\end{equation}
the non-zero Weinhold curvature already present for the bare, charged Rastall-neutral solution. The flatness established above for $R_{\rm Rup}$ is therefore a property special to the conformal (Ruppeiner), and not the parent (Weinhold), representation: the conformal factor $T_H^{-1}$ that cured the extremal regularity in (i) is exactly what converts a curved Weinhold geometry into a flat Ruppeiner one at $K=0$.

\begin{figure}[!htbp]
\centering
\includegraphics[width=\textwidth]{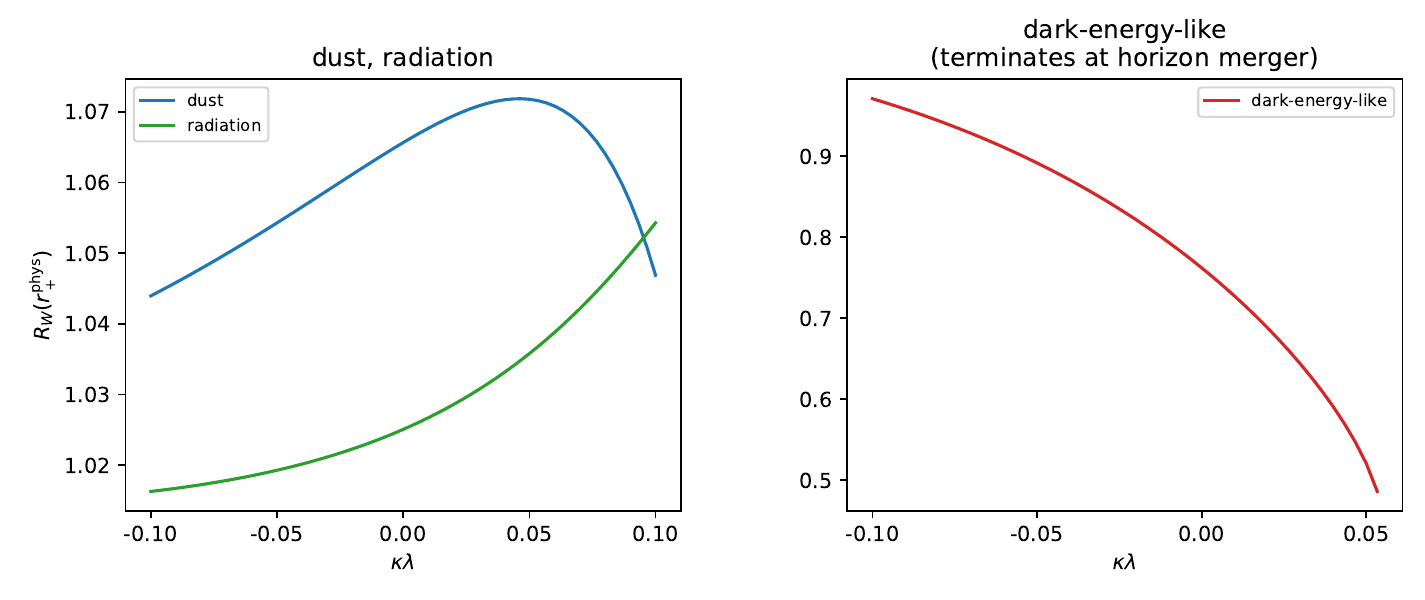}
\caption{\footnotesize Weinhold scalar curvature at the physical outer
horizon as a function of $\kappa\lambda$, for $M=1$, $Q=0.3$, $K=0.1$. Left:
dust and radiation, both of order unity and varying only mildly within the
admissible range. Right: the dark-energy-like sector, which decreases smoothly as the
horizon-merger threshold $\kappa\lambda_\ast\simeq0.056$ of
Sec.~\ref{sec:curvature} is approached, in contrast with the divergence of $R_{\rm Rup}$ at the same threshold (Fig.~\ref{fig:ruppeiner_physical}).}
\label{fig:weinhold_physical}
\end{figure}

Evaluating Eq.~\eqref{eq:RW_closed} at the same physical outer horizon used for Figs.~\ref{fig:CQ_physical}--\ref{fig:ruppeiner_physical} ($M=1$, $Q=0.3$, $K=0.1$), $R_W$ stays of order unity and varies smoothly across the admissible range of $\kappa\lambda$ for all three sectors, with no counterpart of the divergence found for $R_{\rm Rup}$: for dust it rises from $1.044$ at $\kappa\lambda=-0.10$ to a maximum of about $1.072$ near $\kappa\lambda\simeq0.046$ before falling back to about $1.047$ at $\kappa\lambda=+0.10$ (non-monotonic), it increases monotonically from $1.016$ to $1.054$ for radiation over $\kappa\lambda\in[-0.10,0.10]$, and decreases monotonically from $0.971$ at $\kappa\lambda=-0.10$ to $0.52$ at $\kappa\lambda=0.05$ for the dark-energy-like sector. In this last sector, $R_W$ remains finite and only mildly decreasing as $\kappa\lambda\to\kappa\lambda_\ast\simeq0.056$ -- where $T_H\to0$ and both $C_Q$ (Fig.~\ref{fig:CQ_physical}) and $R_{\rm Rup}$ (Fig.~\ref{fig:ruppeiner_physical}) diverge -- confirming point (i) above at the level of the physical horizon: the Weinhold curvature simply does not register the horizon-merger degeneracy that dominates every other diagnostic considered in this section, as shown in Fig.~\ref{fig:weinhold_physical}.

\section{Topological Classification of the Horizon States (Duan--Wei--Liu)}\label{sec:topological}

As a further, qualitatively distinct diagnostic of the same local
stability already probed through $C_Q$ (Sec.~\ref{sec:thermo}) and through
$g^R_{SS}=1/C_Q$ (Eq.~\eqref{eq:gSS_CQ}), we classify the horizon states of
this solution following the topological approach to black-hole
thermodynamics, which builds on the generalized off-shell free energy
introduced by York~\cite{york1986black} and assigns each on-shell black hole a
topological charge via Duan's $\phi$-mapping topological current
theory~\cite{Duan:1979ucg,Duan:1984ws}, as proposed by Wei and
Liu~\cite{wei2022topology} and subsequently extended into a universal,
theory-independent classification scheme by Wei, Liu, and
Mann~\cite{wei2024universal}.

\paragraph*{Construction.} Following Refs.~\cite{wei2022topology,wei2024universal}, one places the black hole, of mass $M(r_+)$ and entropy $S(r_+)=\pi r_+^2$ as in Eqs.~\eqref{eq:E_horizon} and~\eqref{eq:S_area_law}, in a cavity held at an auxiliary inverse temperature $\tau$, and defines the generalized (off-shell) free energy
\begin{equation}\label{eq:F_offshell}
\mathcal F(r_+,\tau)\equiv M(r_+)-\frac S\tau
=\frac{r_+}2+\frac{Q^2}{2r_+}-\frac K2\,r_+^{a+1}-\frac{\pi r_+^2}\tau,
\end{equation}
an on-shell quantity only when $\tau=\beta\equiv1/T_H(r_+)$, i.e.\ exactly at
the Hawking temperature of Eq.~\eqref{eq:THawking}; for a generic, fixed
$\tau$, Eq.~\eqref{eq:F_offshell} is instead defined for every $r_+>0$,
whether or not $r_+$ solves the horizon equation~\eqref{eq:horizon_eq}. A
two-component vector field $\phi=(\phi^{r_+},\phi^\Theta)$ is then built on
the auxiliary half-plane $(r_+,\Theta)$, $\Theta\in(0,\pi)$, with
\begin{equation}\label{eq:phi_field}
\phi^{r_+}\equiv\frac{\partial\mathcal F}{\partial r_+}\bigg|_\tau
=\frac12-\frac{Q^2}{2r_+^2}-\frac{K(a+1)}2\,r_+^{a}-\frac{2\pi r_+}\tau,
\qquad
\phi^\Theta\equiv-\cot\Theta\,\csc\Theta,
\end{equation}
the second component serving only to make $\phi$ a genuine vector field on a
two-dimensional manifold, with $\Theta=\pi/2$ the unique value at which
$\phi^\Theta=0$; every zero of $\phi$ therefore lies on the line
$\Theta=\pi/2$, where it reduces to a zero of $\phi^{r_+}$ alone. Setting
$\phi^{r_+}=0$ in Eq.~\eqref{eq:phi_field} and solving for $1/\tau$
reproduces, term by term, the closed-form Hawking temperature already
derived in Sec.~\ref{sec:thermo},
\begin{equation}\label{eq:tau_onshell}
\frac1\tau=\frac1{4\pi}\left[\frac1{r_+}-\frac{Q^2}{r_+^3}-K(a+1)\,r_+^{a-1}\right]=T_H(r_+),
\end{equation}
so that the zero points of $\phi^{r_+}$ at a fixed $\tau$ are exactly the
horizon radii, among the roots of Eq.~\eqref{eq:horizon_eq}, whose Hawking
temperature equals $1/\tau$: the familiar, on-shell black hole states of
Sec.~\ref{sec:thermo}, nothing more.

\begin{figure}[!htbp]
\centering
\includegraphics[width=\textwidth]{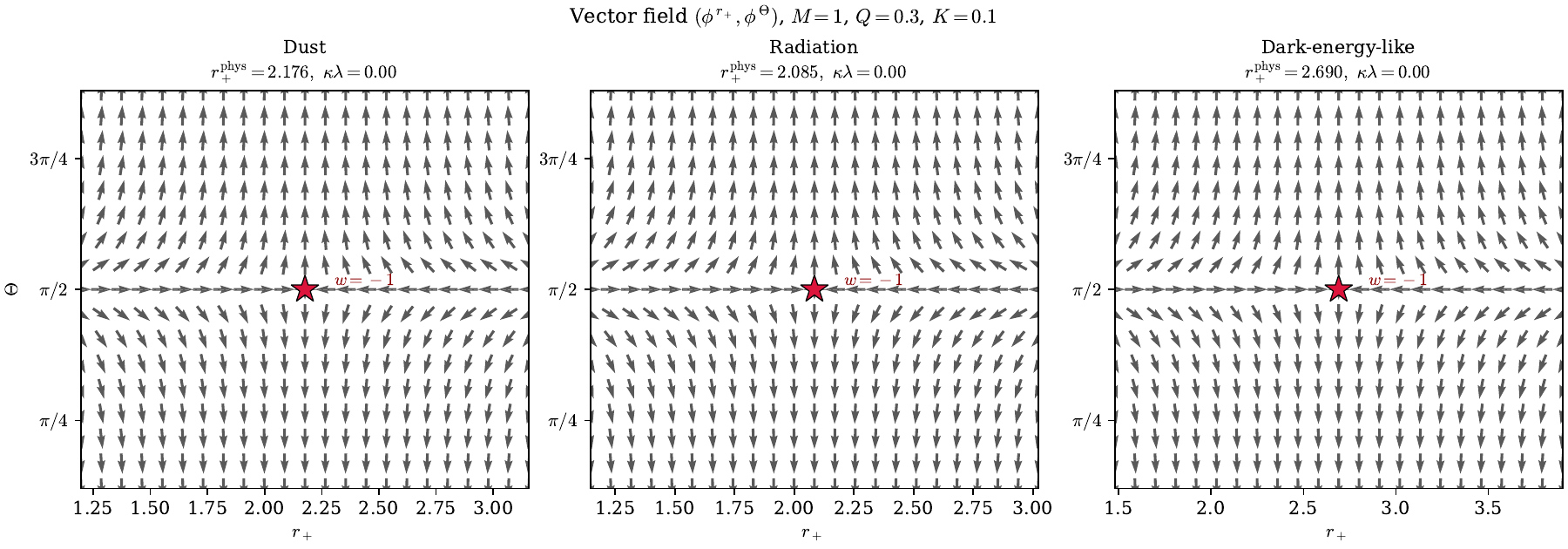}
\caption{\footnotesize Vector field $(\phi^{r_+},\phi^\Theta)$ of
Eq.~\eqref{eq:phi_field} on the $(r_+,\Theta)$ half-plane, for $M=1$,
$Q=0.3$, $K=0.1$, and representative $\kappa\lambda$ in each sector. The
zero point of $\phi^{r_+}$ at $\Theta=\pi/2$ -- the physical outer horizon
already studied in Sec.~\ref{sec:thermo} -- is marked with its winding
number $w$, read off from the local circulation of the field around it
(Eq.~\eqref{eq:w_is_CQ_sign}).}
\label{fig:topological}
\end{figure}

\paragraph*{The winding number as an exact diagnostic of $C_Q$.} By Duan's topological
current theory~\cite{Duan:1979ucg,Duan:1984ws}, each non-degenerate zero point
$r_+^{(i)}$ of $\phi^{r_+}$ is assigned an integer winding number
$w_i=\mathrm{sgn}\big(\partial\phi^{r_+}/\partial r_+\big)\big|_{r_+^{(i)}}$,
and the total topological charge $W=\sum_iw_i$ is the quantity used in
Refs.~\cite{wei2022topology,wei2024universal} to separate black-hole solutions
into universal classes. For the present solution this derivative is
available in closed form, without any further input: differentiating
Eq.~\eqref{eq:phi_field} and using $\partial M/\partial r_+|_{Q,K}=2\pi
r_+\,T_H(r_+)$ -- already established in Eq.~\eqref{eq:first_law_fixedQK} as
an identity holding for every $r_+$ -- together with the on-shell condition
$2\pi/\tau=2\pi T_H(r_+^{(i)})$ at the zero point itself, gives the exact
cancellation
\begin{equation}\label{eq:phi_derivative}
\begin{aligned}
\frac{\partial\phi^{r_+}}{\partial r_+}\bigg|_{r_+^{(i)}}&
=\frac{\partial^2M}{\partial r_+^2}\bigg|_{r_+^{(i)}}-\frac{2\pi}\tau
=\Big[2\pi T_H+2\pi r_+\frac{dT_H}{dr_+}\Big]_{r_+^{(i)}}-2\pi\,T_H\big(r_+^{(i)}\big)\\&
=2\pi r_+^{(i)}\,\frac{dT_H}{dr_+}\bigg|_{r_+^{(i)}}.
\end{aligned}
\end{equation}
Since $r_+^{(i)}>0$ and, by the heat-capacity definition~\eqref{eq:CQ_def},
$C_Q=T_H\,(dS/dr_+)/(dT_H/dr_+)$ with $dS/dr_+=2\pi r_+>0$ identically, the
sign of Eq.~\eqref{eq:phi_derivative} coincides exactly with the sign of
$C_Q(r_+^{(i)})$, so that, for every $(\lambda,w_2,Q,K)$ considered in this
paper,
\begin{equation}\label{eq:w_is_CQ_sign}
w_i=\mathrm{sgn}\,C_Q\big(r_+^{(i)}\big),
\end{equation}
exactly the correspondence advertised in
Refs.~\cite{wei2022topology,wei2024universal}: $w=+1$ for a locally stable state
($C_Q>0$) and $w=-1$ for a locally unstable one ($C_Q<0$).
Figure~\ref{fig:topological} shows the resulting vector field on the
$(r_+,\Theta)$ half-plane for the fiducial parameters used throughout this
paper ($M=1$, $Q=0.3$, $K=0.1$), with the zero point of the physical outer
horizon marked on the line $\Theta=\pi/2$.

\paragraph*{Application to the three sectors, and the reach of the classification.}
Equation~\eqref{eq:w_is_CQ_sign} already settles the local classification at
the single, physical outer horizon used throughout Sec.~\ref{sec:thermo}:
since $C_Q<0$ there for all three sectors and every $\kappa\lambda$ in the
admissible, astrophysically-sized configurations examined
(Fig.~\ref{fig:CQ_physical}), that horizon carries winding number $w=-1$ in
every case -- the same local class as the Schwarzschild black hole and as
the large, Schwarzschild-like branch of Reissner--Nordstr\"om beyond the
ordinary Davies radius ($K=0$ in Eq.~\eqref{eq:CQ_closed}). By Eq.~\eqref{eq:w_is_CQ_sign}, this topological-charge assignment is not merely consistent with but identically equal to the sign of $C_Q$ already tabulated in Sec.~\ref{sec:thermo}: for this entire family of solutions, the winding number reduces, in closed form and for every $(\lambda,w_2,Q,K)$, to the sign of $C_Q$ already available from Eq.~\eqref{eq:CQ_closed}. This exact reduction is itself a non-trivial result -- nothing in the general construction of Refs.~\cite{wei2022topology,wei2024universal} guarantees it a priori -- and it supplies a model-independent, closed-form validation of the Duan/Wei--Liu classification against the thermodynamic stability analysis of Sec.~\ref{sec:thermo}.

A genuinely global topological number $W$ requires scanning $T_H(r_+)$, at
fixed $(\lambda,w_2,Q,K)$, over the \emph{entire} range of $r_+$ -- equivalently, over every mass $M(r_+)$ generated by Eq.~\eqref{eq:E_horizon}, not only the single, astrophysically-sized value $M=1$ to which Sec.~\ref{sec:thermo} deliberately restricts itself (cf.\ its opening \emph{Scope} paragraph). We have checked this numerically for representative $\kappa\lambda$ in each sector; the outcome is closed and unambiguous for dust and radiation, and is stated in closed form below, while the dark-energy-like sector carries one additional, unresolved branch discussed afterward.

\paragraph*{Dust and radiation: a closed, unambiguous global census.} In these two sectors, $T_H(r_+)$ vanishes once, at a generalized extremal radius $r_{\rm ext}(\lambda,w_2;Q,K)$, rises through a single maximum \emph{exactly} at the generalized Davies radius $r_D(\lambda,w_2;Q,K)$ already computed in Sec.~\ref{sec:thermo}, and then decreases monotonically to zero as $r_+\to\infty$ -- precisely the Reissner--Nordstr\"om profile, carried over with $r_D$ shifted by the amounts already quoted there. Consequently, for every generic auxiliary temperature with $0<1/\tau<T_H(r_D)$, Eq.~\eqref{eq:phi_field} has exactly two zeros on the line $\Theta=\pi/2$: a near-extremal one, $r_+^{(1)}\in(r_{\rm ext},r_D)$, on the rising branch of $T_H(r_+)$, with $w^{(1)}=+1$ by Eq.~\eqref{eq:w_is_CQ_sign}; and a large-radius one, $r_+^{(2)}>r_D$, on the falling branch, with $w^{(2)}=-1$ -- the branch containing the astrophysically-sized horizon studied throughout Sec.~\ref{sec:thermo}, and \emph{not}, as a naive reading of Sec.~\ref{sec:curvature} might suggest, the \emph{inner} (Cauchy-type) horizon of the $M=1$ geometry itself, which carries $T_H<0$ and so corresponds to no zero of $\phi^{r_+}$ at any positive $\tau$. The two branches combine to
\begin{equation}\label{eq:W_dust_rad}
W_{\rm dust}=W_{\rm radiation}=w^{(1)}+w^{(2)}=(+1)+(-1)=0,
\end{equation}
identical, sector by sector and for every $\kappa\lambda$ in the admissible range considered throughout this paper, to the bare Reissner--Nordstr\"om value: the fluid term displaces $r_{\rm ext}$ and $r_D$ (Sec.~\ref{sec:thermo}) but leaves this global topological class exactly unchanged. Table~\ref{tab:topological_census} records this result alongside the dark-energy-like case discussed next.

\begin{table}[!htbp]
\centering
\caption{\footnotesize Global topological census of the on-shell branches of $\phi^{r_+}$ (Eq.~\eqref{eq:phi_field}), by sector, at any generic auxiliary temperature with $0<1/\tau<T_H(r_D)$. The near-extremal and large-radius branches, $r_+^{(1)}$ and $r_+^{(2)}$, are common to all three sectors; the dark-energy-like sector carries, in addition, the cosmological-type branch $r_c$ identified in Sec.~\ref{sec:thermo} (Fig.~\ref{fig:CQ_physical}).}
\label{tab:topological_census}
\begin{threeparttable}
\begin{tabular}{lccc}
\toprule
Sector & On-shell branches & Winding numbers $w_i$ & Total $W$ \\
\midrule
Dust & $r_+^{(1)}<r_D<r_+^{(2)}$ & $+1,\,-1$ & $0$ \\
Radiation & $r_+^{(1)}<r_D<r_+^{(2)}$ & $+1,\,-1$ & $0$ \\
Dark-energy-like & $r_+^{(1)}<r_D<r_+^{(2)}$, and $r_c$\tnote{a} & $+1,\,-1$, and $+1$ & $0$\tnote{b} \\
\bottomrule
\end{tabular}
\begin{tablenotes}
\footnotesize
\item[a] $r_c$ is the additional, large-$r$ cosmological-type horizon present throughout the dark-energy-like sector's admissible window, up to the horizon-merger threshold $\kappa\lambda_\ast$ (Sec.~\ref{sec:curvature}).
\item[b] For the two black-hole-type branches $r_+^{(1,2)}$ alone. Whether $r_c$ should be folded into the same total or assigned its own topological number, as discussed below, is left open.
\end{tablenotes}
\end{threeparttable}
\end{table}

\paragraph*{Dark-energy-like sector: the same pair, plus an unresolved cosmological-type branch.} The dark-energy-like sector shares the same near-$r_D$ pair $(r_+^{(1)},r_+^{(2)})$, by an identical local argument, but $T_H(r_+)$ returns to zero a second time, at a Nariai-type radius where a would-be black hole of some other mass has its outer and cosmological-type horizons coincide (the same degeneracy identified, as a function of $\kappa\lambda$ at fixed $M=1$, in Sec.~\ref{sec:curvature}); beyond it, $f'(r_+)$ changes sign, so that a positive physical temperature there is $-f'(r_+)/4\pi$ rather than $+f'(r_+)/4\pi$, the usual convention for a cosmological-type horizon. Because $C_Q$ in Eq.~\eqref{eq:CQ_closed} is built from the ratio $T_H/(dT_H/dr_+)$, its sign is unaffected by this overall flip, so the value already quoted in Sec.~\ref{sec:thermo} ($C_Q\simeq151$ at $\kappa\lambda=0$, $r_c\simeq7.26$) and the resulting $w=+1$ by Eq.~\eqref{eq:w_is_CQ_sign} stand as given, as recorded in Table~\ref{tab:topological_census}. Whether this cosmological-type branch should be folded into the same total $W$ as the two black-hole-type branches, or assigned its own topological number as a thermodynamically distinct de Sitter-type patch (the convention more commonly adopted for multi-horizon spacetimes in this literature), is a modeling choice we do not adjudicate here. A complete, horizon-by-horizon topological census including this branch lies outside the scope adopted in Sec.~\ref{sec:thermo} and is left for future work; by the closed-form identity Eq.~\eqref{eq:w_is_CQ_sign}, however, the outcome of such a census is already fixed exactly, at every horizon, by the $C_Q$ sign available in closed form from Eq.~\eqref{eq:CQ_closed}. This is a strong, falsifiable prediction for any future, more complete topological census of this family.

\section{Conclusion}\label{sec:conclusion}

In this paper we have derived the complete horizon thermodynamics of the charged, Rastall-dressed, Cho--Kim anisotropic-fluid black hole introduced in Sec.~\ref{sec:field_eqs}. That solution -- jointly charged ($Q$) and dressed by the two-pressure
Cho--Kim fluid ($p_1=-\rho$, $p_2=w_2\rho$) -- together with its curvature
invariants, horizon structure, and energy-condition budget, is built and
analyzed in full in the companion paper~\cite{PaperI_optical}, where the
no-go obstruction of Toshmatov, Stuchl\'ik, and Ahmedov~\cite{Toshmatov2023}
is evaded by construction and a resummable logarithmic branch is identified
at the sector-dependent coupling $\kappa\lambda_c(w_2)=(2w_2-1)/[2(1+w_2)]$. We recalled in Sec.~\ref{sec:field_eqs} only the results needed here: the closed-form metric, Eq.~\eqref{eq:f_final}, and the admissible windows of $\kappa\lambda$ fixed by the energy conditions.

Within this admissible range, it is once more the dark-energy-like sector
that proves structurally the richest: throughout its admissible window it
possesses a third, large-$r$ cosmological-type horizon, and as
$\kappa\lambda$ grows toward the asymptotic-flatness threshold
$a_{\rm DE}\to2$ this horizon closes in on and ultimately coalesces with
the outer black-hole horizon, erasing both in a Nariai-type merger
(Sec.~\ref{sec:curvature}). As shown in Sec.~\ref{sec:thermo}, it is
exactly this merger that terminates the dark-energy-like heat-capacity
and free-energy curves.

Having established the geometric admissibility of the solution, we derived, for the first time for this class of anisotropic-fluid black holes, its complete horizon thermodynamics. Re-deriving the generalized Misner-Sharp mass and the first law directly from our own field equations, at fixed $\kappa$ and including the charge $Q$, we found that the horizon entropy obeys the ordinary area law, $S=A/4$, \emph{unmodified by the Rastall coupling}. This contrasts with the corrected entropy $S=\big(1+2\kappa\lambda/(4\kappa\lambda-1)\big)A/4$ previously derived by Moradpour and Salako and by Lobo \textit{et al.} \cite{Moradpour:2016dgp,lobo2018thermodynamics} for a framework in which $\kappa$ is additionally rescaled with $\lambda$. This result, verified to hold identically for every $(\lambda,w_2,Q,K)$, closes the first law $dM=T_H\,dS+\Phi\,dQ+\mathcal A\,dK$ exactly and automatically guarantees the second law, $dS\geq0$, throughout the admissible parameter range. This is a guarantee the imported Moradpour--Salako/Lobo entropy does not share, since its prefactor turns negative for $0<\kappa\lambda<1/4$.

We further established an exact Smarr formula, $M=2T_HS+\Phi Q-a(\lambda,w_2)\,\mathcal{A}K$, in which the fluid amplitude $K$ carries the non-trivial scaling weight $-a(\lambda,w_2)$ rather than the naive unit charge-like weight; and we showed, via the heat capacity $C_Q$ and the Helmholtz free energy $F$, that the black holes considered here are both locally and globally thermodynamically disfavored relative to flat space ($C_Q<0$, $F>0$) for the astrophysically sized configurations examined, just as for ordinary Schwarzschild and Reissner--Nordstr\"om black holes, while the dark-energy-like heat capacity approaches (without crossing) zero as the horizon-merger threshold is approached.

We further constructed the Weinhold and Ruppeiner thermodynamic geometries of the solution, obtaining the scalar curvature of each in closed form and tracing every singular locus found there to the Cho--Kim fluid itself rather than to the charge or the Rastall coupling in isolation; and we classified the horizon states topologically in the sense of Duan and Wei--Liu, establishing in closed form, for this entire family of solutions, an exact identity between the resulting winding number and the sign of $C_Q$. This is a non-trivial, model-independent cross-check of the topological approach against the thermodynamic stability analysis, rather than an assumed or merely numerical agreement. Beyond this local result, we established the genuinely global topological census for this solution (Table~\ref{tab:topological_census}): for the dust and radiation sectors, the near-extremal and large-radius on-shell branches combine to $W=0$, identical to bare Reissner--Nordstr\"om, while the additional cosmological-type branch found throughout the dark-energy-like sector's admissible window is left, as a genuinely open modeling choice, for future work.

Altogether, this charged, Rastall-dressed, Cho--Kim black hole stands as a
concrete, self-consistent example of an environmentally embedded black hole,
now examined thermodynamically rather than optically. The horizon
thermodynamics worked out in Sec.~\ref{sec:thermo} adds an independent,
thermodynamic data point to the Visser/Darabi--Sakti disagreement recalled
in Sec.~\ref{sec:intro}, on whether matter obeying a genuine equation of
state renders Rastall gravity operationally distinct from General
Relativity.

Several extensions remain open. The static, spherically symmetric
construction presented here should first be generalized to stationary,
rotating configurations: besides being a necessary step for comparison
with realistic astrophysical black holes, rotation is expected to enter
the Smarr identity, Eq.~\eqref{eq:smarr}, and the first law,
Eq.~\eqref{eq:first_law_full}, through an explicit angular-momentum term,
and to reshape the Weinhold and Ruppeiner curvatures of
Sec.~\ref{sec:ruppeiner} once $J$ is admitted as an independent
thermodynamic variable. Second, it remains to be seen whether the sign
change of $C_Q$ at the Davies radius $r_D(\lambda,w_2;Q,K)$
(Sec.~\ref{sec:thermo}), or the Nariai-type horizon merger of the
dark-energy-like sector (Sec.~\ref{sec:curvature}), leaves an
identifiable imprint on the quasinormal-mode spectrum of this solution,
which has yet to be computed and could serve, in the spirit of the
conjectured link between thermodynamic phase transitions and
quasinormal-mode behaviour, as an independent probe of the phase
structure established here. Third, a near-extremal analysis of the heat
capacity and Smarr identity as $r_+\to r_D(\lambda,w_2;Q,K)$ could
likewise reveal genuine phase-transition behaviour not captured by the
comparably sized configurations considered in this work. Fourth, the
open modeling choice already flagged in Sec.~\ref{sec:topological}
(Table~\ref{tab:topological_census}) -- whether the cosmological-type
branch $r_c$ of the dark-energy-like sector carries its own topological
charge, and its own first law and Smarr identity, rather than borrowing
those derived here for the black-hole-type horizons alone -- calls for a
genuinely multi-horizon extension of the present framework. Finally,
recasting $\kappa\lambda$, or an associated effective cosmological term,
as a thermodynamic pressure in an extended phase space would open the
door to a $P$--$V$ criticality analysis of this family, complementing
the fixed-$\kappa$ stability results of Sec.~\ref{sec:thermo}.

\section*{Declarations}

\subsection*{Ethics approval and consent to participate}
Not applicable.

\subsection*{Consent for publication}
Not applicable.

\subsection*{Availability of data and materials}
The data that support the findings of this study, including the scripts used to generate the numerical horizon-thermodynamics, thermodynamic-geometry, and topological-classification results presented in this work, are available from the corresponding author upon reasonable request. All analytical results are derived in full within the manuscript.

\subsection*{Related manuscripts}
This manuscript is the second of two companion studies of the same
charged, Rastall-dressed, Cho--Kim anisotropic-fluid black hole. The
companion paper, deriving the solution and its geometric and
optical/lensing properties, is submitted separately~\cite{PaperI_optical}.
Both manuscripts are intended to be read independently.

\subsection*{Competing interests}
The authors declare no conflict of interest.

\subsection*{Funding}
The authors declare that no funds, grants, or other support were received during the preparation of this manuscript.

\subsection*{Authors' contributions}
\textbf{A.~Lagheryeb}: Conceptualization, Methodology, Software,
Formal analysis, Investigation, Writing -- original draft,
Visualization. \textbf{A.~Daassou}: Conceptualization, Methodology, Software,
Validation, Writing -- review \& editing, Supervision, Project
administration. \textbf{T.~Toghrai}: Methodology, Software, Validation, Writing --
review \& editing. \textbf{R.~Benbrik}: Supervision, Writing -- review \& editing,
Funding acquisition.

\subsection*{Acknowledgements}
This work was carried out using the research infrastructure of the Laboratory of Physics, Energy, Environment, and Applications (LP2EA), Faculty of Applied Sciences of Safi, Cadi Ayyad University, whose support the authors gratefully acknowledge.
\bibliographystyle{unsrtnat}
\bibliography{1references}

\end{document}